\documentclass[lettersize,journal]{IEEEtran}
\usepackage{amsmath,amsfonts}
\usepackage{algorithm}
\usepackage{algpseudocode}
\usepackage{array}
\usepackage{subcaption}
\usepackage{booktabs}
\usepackage{textcomp}
\usepackage{stfloats}
\usepackage{url}
\usepackage{verbatim}
\usepackage{graphicx}
\usepackage{cite}
\usepackage{xcolor}
\usepackage{bm}
\usepackage{amsthm} 
\usepackage{amssymb} 

\newtheorem{theorem}{Theorem}

\newtheorem{prop}{Proposition}
\newtheorem{defn}{Definition}

\begin{document}

\title{GNN-based Structured  Bayesian Inference for Multi-grid Localized Statistical Channel Modeling}
\author{Yiheng~Wang,~\IEEEmembership{Graduate Student Member,~IEEE,} Ye~Xue,~\IEEEmembership{Member,~IEEE}, Shutao~Zhang,~\IEEEmembership{Graduate Student Member,~IEEE}, and~Tsung-Hui~Chang,~\IEEEmembership{Fellow,~IEEE}
	\thanks{Part of this work was presented at the IEEE ICC 2024 \cite{wang2024neural}.
 
 The work was supported in part by the National Key Research and Development Program of China under Grant 2023YFB2904804, the National Natural Science Foundation of China under Grant 62301334, and the Guangdong Major Project of  Basic and Applied Basic Research (No.  2023B0303000001). {\em (Corresponding authors: Ye Xue)}. \\  
   Yiheng~Wang and Ye~Xue are with Shenzhen Research Institute of Big Data, School of Data Science, The Chinese University of Hong Kong, Shenzhen, Guangdong 518172, China (e-mail: yihengwang1@link.cuhk.edu.cn, xueye@cuhk.edu.cn).\\ 
   Shutao~Zhang and Tsung-Hui~Chang  are with the Shenzhen Research Institute of Big Data,  School of Science and Engineering, The Chinese University of Hong Kong-Shenzhen, Guangdong 518172, China (email: shutaozhang@link.cuhk.edu.cn, tsunghui.chang@ieee.org). }}%



\maketitle
\begin{abstract}
Localized statistical channel modeling (LSCM) is an efficient channel modeling framework recently proposed for wireless network optimization which learns the angular power spectrum (APS) of the downlink channel from the beam-wise reference signal receiving power (RSRP). {However, the conventional LSCM is only based on RSRP measurements from one single geographical grid and ignores the inherent property of spatial consistency over wireless channels, resulting in suboptimal performance.} To this end, we consider the LSCM in a manner of multiple geographical grids and further propose a novel graph-based approach for the multi-grid LSCM, called the accelerated Markovian variational Bayesian graph neural network (AMVB-GNN). The AMVB-GNN leverages a heterogeneous Markovian graph representation to capture the structured {sparsity} in the channel APSs and employs refined variational Bayesian inference (VBI) to learn the {APSs of multiple grids}. Notably, the design of AMVB-GNN eliminates {the exact matrix inversion operations required in conventional VBI}, thereby enhancing computational efficiency. Additionally, we demonstrate the partial permutation equivalence of AMVB-GNN, ensuring both interpretability and reliability. To address the issue of the demand for ground-truth APSs labels, we propose an unsupervised training loss function. Extensive simulation experiments validate the effectiveness and efficiency of the proposed AMVB-GNN model.
\end{abstract}


\section{Introduction}

\IEEEPARstart{W}{ith} the ever-growing demands for seamless connectivity in the next generation of wireless networks, parameter optimization problems{, such as optimizing the antenna parameters, beam parameters, and transmit power within these networks,} have become not only more complex but also increasingly ubiquitous across a myriad of communication applications\cite{10155734}. These facts encompass a diverse range of scenarios, all intricately aimed at enhancing the overall quality of the user experience, reflecting the dynamic landscape and evolving nature of modern communication technologies\cite{rodriguez2020network, bi2019engineering}. A major challenge in network optimization is the need for accurate and cost-effective assessment of network performance. Currently, drive tests (DTs) \cite{hapsari2012minimization} are used to evaluate user experience, but they are expensive, environmentally unfriendly, and limited in evaluating only the running configuration.

To address these issues, system-level simulations with accurate modeling of radio propagation are in urgent demand\cite{10155734}. Crucially, the channel model stands out as the cornerstone of such a simulator, as it adeptly captures the localized physical geographical structures providing a reliable assessment of network parameter optimization. However, conventional channel modeling methods, such as traditional statistical modeling and deterministic channel modeling methods, frequently fall short in addressing the specific demands of offline network optimization. Traditional statistical models like geometry-based stochastic models (GBSM)\cite{wang2018survey} have been constrained to generic scenarios, lacking the granularity required to capture specific localized environments. Meanwhile, deterministic channel models, such as ray tracing\cite{he2018design}, depend heavily on high-fidelity map data and involve computationally intensive calculations utilizing Maxwell's equations, which may not always be readily accessible. 

In contrast, a recent advancement in the field, the physics-based and data-driven localized statistical channel modeling (LSCM) method \cite{zhang2023physics,zhang2023statistical}, presents a novel approach. LSCM unveils the localized multi-path structure and topography of the network via estimating the channel angular power spectrum (APS), enabling accurate prediction of the network performance under different parameter settings. Moreover, it only utilizes beam-wise reference signal receiving power (RSRP) from DTs or historical measurement reports (MR), as opposed to the conventional high-dimensional channel impulse response (CIR), which significantly reduces the complexity of data collection.  {However, the conventional LSCM method relies solely on RSRP data from a single geographical grid, which is limited by insufficient prior knowledge of the spatial correlation of the channel. Due to the high coherence of the measurement matrix of the sparse statistical APS in LSCM, conventional solvers suffer from suboptimal performance \cite{candes2005decoding}.} Moreover, the large volume of multi-grid RSRP data obtained during DTs is often ignored, preventing conventional LSCM from fully utilizing the available data. This results in a suboptimal and inefficient performance of the conventional solution. Furthermore, conventional LSCM aims to recover the single-grid sparse APS from single-grid RSRP. In multi-grid LSCM, APSs with additional structured sparse priors should be estimated using a larger volume of multi-grid RSRP data. {Meanwhile, scalability to distinct datasets with varying dimensions in multi-grid scenarios, such as the number of grids within a specific and localized environment, is required in engineering applications. This leads to three main challenges for multi-grid LSCM: 1) How can the channel correlation be exploited by effectively leveraging the multi-grid data? 2) How can the correlated multi-grid APSs be efficiently recovered from multi-grid RSRP? 3) How can the scalability needed for diverse and evolving network scenarios be well achieved even when the labeled training samples are limited?}

\subsection{Related Works}
{
There are a very limited number of approaches designed specifically for multi-grid LSCM. Therefore, we survey not only the methods that are directly applicable to multi-grid LSCM but also those that have the potential to address its three main challenges. 

Conventional LSCM has recently been proposed in \cite{zhang2023physics}. It estimates the statistical APS from single-grid RSRP data by formulating a sparse recovery problem through first- and second-order statistical relationships. The authors also proposed an orthogonal matching pursuit-type algorithm to solve the sparse recovery problem, achieving reliable performance. However, conventional LSCM struggles with limited knowledge of spatial consistency among APSs of adjacent channels and ignores the fact that RSRP is collected from multiple grids. The initial attempt for multi-grid LSCM is presented in \cite{ning2022multi}, the approach can be regarded as a variant of GroupLASSO \cite{friedman2010note}. Different from GroupLASSO, it adopted a max regularization term to enforce structured sparsity of APSs in multi-grid LSCM. Though this non-differentiable but convex formulation can be solved via proximal gradient descent, the performance is sensitive to the choice of the max regularizer parameter value. Moreover, a significantly large element in the APSs within grids can dominate the regularization term, risking neglecting informative but less prominent grids, leading to biased solutions where the elements in adjacent grids may not share a similar sparse structure. Additionally, the algorithm is inefficient due to the costly proximal steps required in each iteration.

{In addition to the above methods designed directly for LSCM, variational Bayesian inference (VBI) \cite{tzikas2008variational} is a promising method. 
For the simpler single-grid LSCM, VBI can be used to simplify the proposed posterior distributions to be in the form of a probabilistic graphical model (PGM) \cite{borgelt2002graphical} by approximating them with tractable ones by the mean field theory \cite{parisi1989statistical}, which optimizes a simpler distribution to be as close as possible to the true posterior. Also, it can be used for multi-grid LSCM, as it is capable of recovering the structured sparse signals by introducing powerful hierarchical sparse priors \cite{lian2019user,liu2020robust}}. However, current VBI methods are sensitive to hyperparameters and suffer from high complexity due to necessary matrix inversion operations. State-of-the-art algorithms like Turbo-VBI \cite{liu2020robust} suffer from long execution times due to double-loop iterations, impacting efficiency.

In another line of research, deep learning (DL)-based methods may help with the efficiency issue. \cite{he2018deep} presented a learned denoising-based approximate message passing (AMP) network, and \cite{ma2021model} proposed a multiple measurement-vectors learned AMP network by unfolding method \cite{monga2021algorithm} to reduce iterations. \cite{yu2023adaptive} introduced a fixed-point network for sparse channel estimation. These methods can eliminate the iterations in conventional methods, therefore improving efficiency. However, they usually directly adopt multilayer perceptrons (MLPs) for parameterization, neglecting the physical mechanisms and existing problem structures in original wireless tasks. Moreover, most of these methods require large, labeled training datasets, which is a significant limitation in multi-grid LSCM due to the scarcity of ground truth APS data. {To improve scalability while avoiding the need for lots of training data samples, one promising approach is to employ graph neural networks (GNNs) \cite{wu2020comprehensive, he2021overview}. While GNNs are able to exploit the graph topology and dependencies of correlational data among multiple grids \cite{lee2020graph}, the core aspect of GNN design, namely graph representation construction \cite{he2023gnn}, needs to be tailored to our multi-grid LSCM task.}

}

\subsection{Motivations and Contributions}

{To summarize, few conventional algorithms can effectively resolve the three challenges in multi-grid LSCM. These algorithms are either unable to leverage the structured sparsity or display sensitivity to hyperparameters and encounter computational inefficiencies. Although existing DL-based methods show potential to improve the efficiency of conventional methods, the design of neural networks often lacks consideration of the problem's inherent structure, which may lead to a less compact reparameterization. Furthermore, existing learning-based models heavily rely on offline training, demanding extensive datasets and the laborious task of collecting exhaustive labels, which can be a significant obstacle in the context of multi-grid LSCM.} In this work, we propose a GNN-based VBI scheme, named AMVB-GNN (Accelerated Markovian Variational Bayesian Graph Neural Network), for the structured sparse recovery problem in multi-gird LSCM. The key contributions are summarized as follows:
\begin{itemize}
    \item  \textbf{Heterogeneous Markovian Graph Representation:} We first propose a novel heterogeneous Markovian graph, called HeteMarkov-Graph, specifically tailored for the multi-grid LSCM problem. This graph captures the intricate relationship between the beam-wise RSRP and the multi-grid structured sparse APS based on the Markovian priors, which plays a crucial role in enhancing the resilience of the proposed graph-based VBI model against hyperparameters.
    \item  \textbf{Accelerated Graph Neural Network Enhanced Markovian VBI:} Based on the HeteMarkov-Graph, we present a novel graph-based Markov-GNN module that autonomously learns the structured sparsity. Then we align its forward data path with the message-passing flow of a proposed inverse-free VBI to reduce the computation burden of existing methods. Interleaving Markov-GNN and inverse-free VBI modules, a novel model-driven unsupervised AMVB-GNN architecture is proposed. This unique approach markedly diminishes the need for extensive training data, setting it apart from {conventional unfolding methods\cite{monga2021algorithm}}, and thereby positioning it as a cutting-edge solution in the realm of graph-based neural networks.
    \item   \textbf{Partial Permutation Equivalence Property:} We establish that our  AMVB-GNN exhibits the crucial property of partial permutation equivalence. This characteristic not only enhances learning efficiency but also serves as a safeguard against overfitting, fostering robust generalizability in the model's performance.
\end{itemize}

\textit{Notations:} {$\mathbb R$, $\mathbb C$ and $\mathbb{B}$ stand for the set of real numbers, the set of complex numbers and the set of binary numbers (0 and 1) respectively. The operator $(\cdot)^\textnormal{T}, (\cdot)^\textnormal{H},\|\cdot\|_1$, $\|\cdot\|_2$, $\otimes$ and $\odot $ represent transpose, Hessian transpose, $\ell_1$-Norm, $\ell_2$-Norm, Kronecker product and inner-product respectively. $\mathbb E[\cdot]$ denotes the expectation. $\{a_l\}_l^{L}$ represents concatenated matrix by concatenating all $L$ elements $a_l, \forall l\in[L]$, where $[L]=\{1,2,3,\cdots,L-1,L\}$. The definition of frequent notations in this paper is summarized in TABLE \ref{tab:my_label}.

The remaining part of this paper is organized as follows. Section \ref{sec:2} identifies the system model of multi-grid LSCM and formulates the corresponding sparse signal recovery problem. Next, the classic VBI, including the probabilistic model and algorithm, is reviewed and refined for the multi-grid LSCM and {the Markov chain prior assumption is also verified in Section \ref{sec:3}}}. {Section \ref{sec:new} illustrates the motivation and details of the design novel graph presentation named after HeteMarkov-Graph while Section \ref{sec:4} elaborates on the design of AMVB-GNN in detail.} Several key properties of AMVB-GNN are analyzed in Section \ref{sec:5}. Simulation and numerical results are then presented in Section \ref{sec:6}. Finally, Section \ref{sec:7} concludes the paper and discusses the future plan.
\section{Sytem Model of Multi-grid LSCM}\label{sec:2}

\subsection{RSRP Acquisition}

\begin{figure}[htbp]
    \centering
    \includegraphics[width=0.45\textwidth]{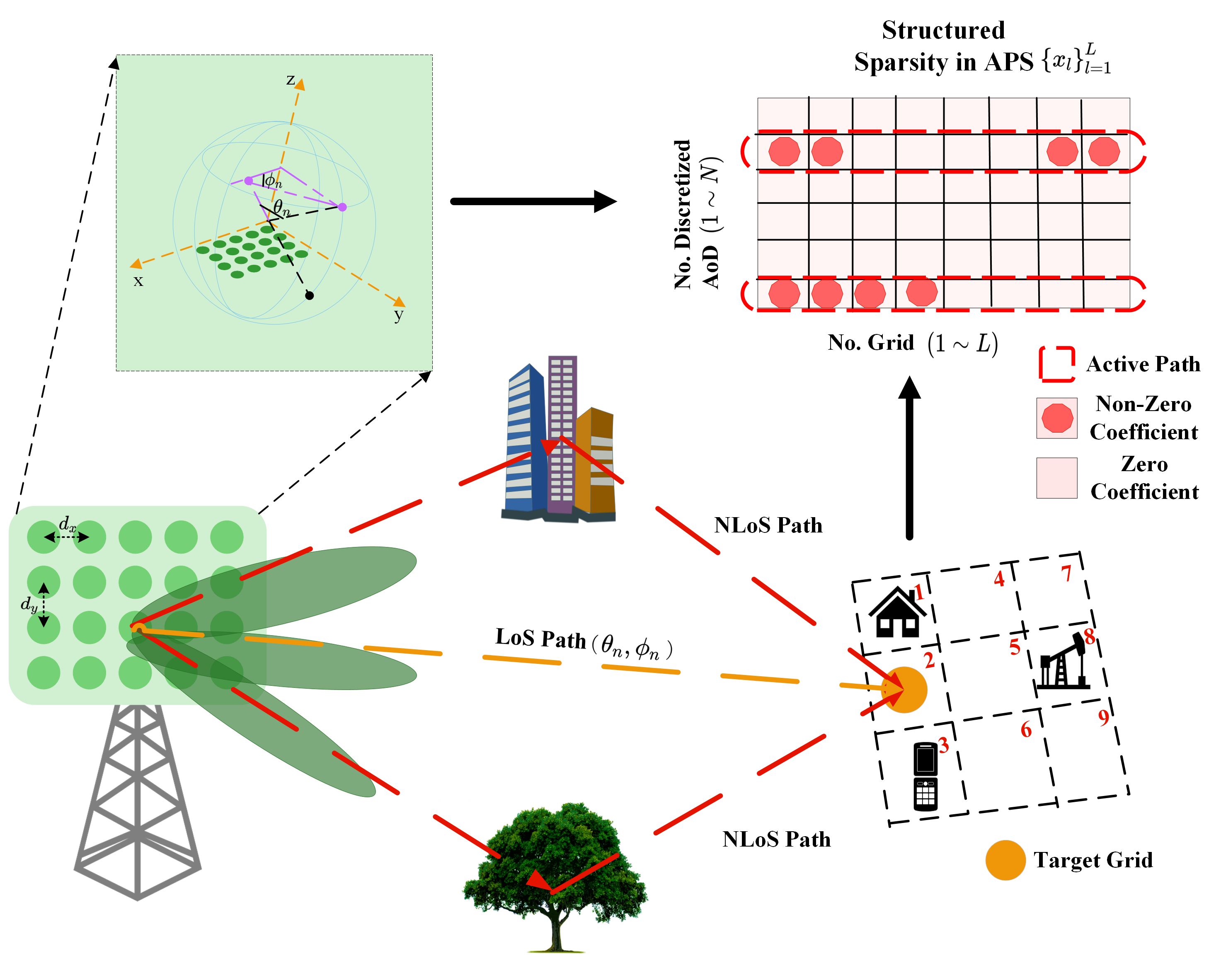}
    \caption{Dowlink system of multi-grid LSCM with the illustration of structured sparsity in APS. The {orange line} represents the line of sight (LoS) channel path, while the red line denotes the non-line of sight (NLoS) path. The tilt angle of departure (AoD), denoted as $\theta_n$, is defined as the angle between the channel path and the $x$-$z$ plane. Conversely, the azimuth AoD, denoted as $\phi_n$, represents the angle between the projection of the channel path on the $x$-$z$ plane and the $z$-axis. The sparsity of $\bm{x}_l$ arises from the constrained number of scatterers and the stationary nature of the environment. This sparsity is reflected in the column-wise elements of the APS $\left\{ {\bm x}_l \right\}_{l=1}^{L}$. Spatial coherence leads to similarities between the channel paths of the $l$-th grid and its neighboring grids, resulting in burst sparsity, a phenomenon observed in both the row-wise elements of APS $\left\{ {\bm x}_l \right\}_{l=1}^{L}$. {For instance, to transform a $3 \times 3$ square grid structure into a $1$-D array structure, number each grid sequentially from $1$ to $9$ in the top right corner and then list these numbers in order from $1$ to $9$. Then the APSs within $L=9$ multi-grid scenario will be recovered by using the collected RSRPs in a $1$-D array structure together with the collected measurement matrix $\bm \Psi$ for the multi-grid LSCM task.}}
    \label{fig:System Model}
\end{figure}

We consider a massive multiple-input multiple-output (MIMO) downlink wireless communication system where the base station (BS) is equipped with an   $N_T\!=\!N_x\!\times\! N_y$-antenna uniform planar array (UPA) featuring distinct spacing parameters $d_x$ and $d_y$ in orthogonal directions, {as shown in Fig.~\ref{fig:System Model}}. The BS transmits reference signals by using different beams from the codebook $\bm{W}=[\bm{w}_1,\ldots,\bm{w}_M]\in\mathbb{C}^{ N_T\times M}$ to sweep the angular space. 

\begin{table}[htbp]
    \centering
\caption{Summary of Notation}
\label{tab:my_label}
    \begin{tabular}{|c|c|} \hline 
         \textbf{Notation}&\textbf{Defintion} \\ \hline 
         $N_T$&The number of the transmit antennas in the BS\\ \hline 
         $N$&The number of angular divisions of 3D free space \\ \hline 
         $L$&The number of the grid \\ \hline
         $M$&The number of beams \\ \hline
         $T$&The number of times of sampling within the collecting period\\ \hline
         $\bm w_m$&The precoding matrix
of the $m$-th beam \\ \hline
$\bm W$&The whole precoding matrix\\ \hline
         $\theta_n$& Tilt AoD, discretized as $[\theta_1, \theta_2, \cdots, \theta_N]$\\ \hline 
       
         $\phi_n$&Azimuth AoD, discretized as $[\phi_1, \phi_2, \cdots, \phi_N]$ \\ \hline 
        $d_x$ & Spacing of adjacent antennas of the horizontal direction \\ \hline 
        $d_y$ & Spacing of adjacent antennas of the vertical direction  \\ \hline 
        $\alpha_{n,l,t} $& The channel gain for the $n$-th path within $l$-th grid at $t$-th time. \\ \hline
        $\bm{s}(\theta_{n},\phi_{n})$ &The array steering vector in the angle $(\theta_{n},\phi_{n})$\\ \hline
         $\bm{S}$ &The array steering matrix\\ \hline
         ${\bm y}_l$& The expected RSRP at the $l$-th grid\\ \hline
         ${\bm x}_l$& The APS at the $l$-th grid \\ \hline
         ${\bm \Psi} $& The measurement matrices \\ \hline
         $ \{\beta_l\}_{l=1}^L$&The latent variable \textit{precision of the noise} \\ \hline 
         $ \{\bm \lambda_l\}_{l=1}^L$&The latent variable \textit{precision of the signal} \\ \hline 
         $ \{\bm v_l\}_{l=1}^L$&The latent variable \textit{support}  \\ \hline 
         ${\bm \Theta} $& The learnable parameters of AMVB-GNN \\ \hline
    \end{tabular}
\end{table}

In downlink systems, the BS first sweeps the serving region using either the synchronization signal block (SSB) beams or the channel state information reference signal (CSI-RS) beams. When collecting data for network optimization, the measurement equipment in a specific location grid can measure the RSRP and report to the BS {in $T$ samples within the period where the channel is relatively stationary}. Specifically, the RSRP of the $m$-th beam reported from the $l$-th  grid at the $t$-th {sample}  is given by
\begin{equation}
rsrp_{m,l,t}=P|\bm{h}^\textnormal{H}_{l,t}\bm{w}_m|^2,
\label{eq:rsrpmlt}
\end{equation}
where  $P$ is the transmit power of the BS and $\bm{h}_{l,t}\in\mathbb{C}^{N_T}$ is {the channel coefficients of multi-antennas} at the corresponding $l$-th grid at the $t$-th {sample}.

\subsection{Structured Sparsity in APSs of Multi-grid LSCM}
{Considering a widely used multi-path channel model with $\tilde{N}$ paths, and after discretizing the {AoD space} into $N\gg\tilde{N}$\footnotemark space angles \cite{lian2019user}, the coverage region of the BS is also divided into $L$ location grids, as presented in Fig.~\ref{fig:System Model}. Following the well-known multi-path  channel model \cite{tse2005fundamentals}, $\bm{h}_{l,t}$ in (\ref{eq:rsrpmlt}) can be represented by}
\footnotetext{
When $N$ is small, the angular resolution decreases, potentially causing distinct channel paths to be inaccurately estimated as a single path, consequently diminishing the precision of channel modeling. Conversely, with an excessively large $N$, while the angular resolution can be improved, it also heightens the challenge of accurately estimating channel paths.}
\begin{equation}\label{discretizing}
    \bm{h}_{l,t}= \sum_{n=1}^N \bm{s}(\theta_{n},\phi_{n})\alpha_{n,l,t},
\end{equation}
where  $\theta_{n}$, $\phi_{n}$ and $\alpha_{n,l,t}$ are the tilt AoD, azimuth AoD, and the corresponding complex channel gain for the $n$-th potential path, respectively. Note that if there does not exist a path in the discrete angle $\left( \theta_{n}, \phi_{n}\right)$, the corresponding channel gain $\alpha_{n,l,t}$ is zero. $\bm{s}(\theta_{n},\phi_{n})\in \mathbb{C}^{N_T}$ is the array steering vector, whose expression varies among different array geometries.  Under our assumption, the array steering vector is defined as follows:
{
\begin{align}\label{steering}
	\bm{s}\left( \theta_{n}, \phi_{n} \right) =& \bm{s}_x\left( \theta_{n}, \phi_{n} \right) \otimes \bm{s}_y\left( \theta_{n} \right), \\
	\bm{s}_x\left( \theta_{n}, \phi_{n} \right) =& [1,  e^{-j\frac{ 2\pi}{\lambda}d_x\cos \theta_n\sin \varphi_n}, \cdots \nonumber \\
 &, e^{-j\frac{ 2\pi}{\lambda}\left( N_x - 1 \right)d_x\cos \theta_n\sin \phi_n}  ]^\textnormal{T}, \nonumber \\
	\bm{s}_y\left( \theta_{n} \right) =& \left[1,e^{-j\frac{2\pi}{\lambda}d_y\sin \theta_n }, \cdots,  e^{-j\frac{2\pi}{\lambda}\left( N_y - 1 \right)d_y\sin \theta_n } \right]^\textnormal{T} \nonumber.
\end{align}
}

Without loss of generality, we assume that $\alpha_{n,l,t}$ are independent among different potential $n$-th path, with phase following the uniform distribution over $[ -\pi,\pi]$. Defining $\bm{\alpha}_{l,t}=[ \alpha_{1,l,t},\ldots,  \alpha_{N,l,t}]^\textnormal{T}$, it can be inferred that  APS at the $l$-th grid 
\begin{align}
    \bm{x}_l=\mathbb{E}_{T}[|\bm{\alpha}_{l,t}|^2],
\end{align}  remains unchanged due to the static environment \cite{zhang2023physics}. Let $\bm{rsrp}_{l,t}=[ rsrp_{1,l,t},\ldots,  rsrp_{M,l,t}]^\textnormal{T}$, and define the steering matrix $\bm{S}\in \mathbb{C}^{N_T\times N}$ by $\bm{S}=\left[\bm{s}(\theta_{1},\phi_{1}),\ldots, \bm{s}(\theta_{N},\phi_{N})\right]$. As already derived  in \cite{ning2022multi}, we can obtain the following statistical relationship
\begin{equation}\label{Loss}
    \mathbb{E}_{T}[\bm{rsrp}_{l,t}]=\big(|\bm{W}^\textnormal{H}\bm{S}|^2)\bm{x}_l,
\end{equation}
where the expectation $\mathbb{E}_T$ is taken over $T$ successive {samples} and $|\cdot|^2$  takes the element-wise absolute value and  square. Due to the limited number of scatterers and the {stationarity} of the environment,  $\bm{x}_l$ is usually sparse \cite{yu2023adaptive}, which is also {illustrated} in column-wise elements in APS in Fig. \ref{fig:System Model}.

After collecting {he RSRP samples} at the $l$-th grid over {total $T$ collected samples} from driving tests or history records,  we can approximate the expected RSRP by computing the arithmetic mean of the RSRP collection. Therefore, we have 
\begin{equation}\label{obs}
    \bm{y}_l=\frac{1}{T}\sum_{t=1}^T\bm{rsrp}_{l,t}={\bm \Psi}\bm{x}_l+\bm{n}_l, \ \forall l\in[L],
\end{equation}\label{obss}where we have ${\bm \Psi} \triangleq \big(|\bm{W}^\textnormal{H}\bm{S}|^2)$ and $\bm{n}_l$ represents the residual noise, which accounts for {approximation errors, w.r.t. measurement noise.}

{By spatial consistency, the channel paths of one grid may be similar to its adjacent grid’s channel paths}, which causes burst sparsity\cite{liu2016exploiting}, as is also shown in the row-wise elements of APS in Fig. \ref{fig:System Model}. Therefore, our objective is to jointly estimate the APS with structured sparsity of multiple grids, denoted by $\left\{ {\bm x}_l \right\}_{l=1}^{L}$, from the received RSRP signals $\left\{ {\bm y}_l \right\}_{l = 1}^{L}$ and the measurement matrices $\bm \Psi$. This task can be summarized as a structured sparse signal recovery problem within the multi-grid LSCM scenario. 

\section{The proposed three-layer hierarchical structured VBI}\label{sec:3}

\subsection{Review of Classic VBI}
For certain sparse signal recovery problems, conventional VBI stands as a formidable tool, leveraging
{the three-layer hierarchical structured (3LHS) sparse prior model {\cite{liu2019sparse}}} to capture the specific structure of sparse signals while concurrently integrating the uncertainties stemming from imperfect prior information. As we have formulated the multi-grid LSCM task as a sparse signal recovery model in Section \ref{obss}, we can first follow the conventional 3LHS VBI method to obtain the MAP estimation of $\left\{ {\bm x}_l \right\}_{l=1}^{L}$ requiring its likelihood and the prior probability  via:
\begin{equation}
\begin{aligned}
  \{ {\bm x}^*_l \}_{l=1}^{L}&=\underset{\{ {\bm x}_l \}_{l=1}^{L}}{\arg \max}\quad p( \{ {\bm x}_l \}_{l=1}^{L}|\{ {\bm y}_l \}_{l = 1}^{L}) \\
  &=\underset{\{ {\bm x}_l \}_{l=1}^{L}}{\arg \max}\quad \underbrace{p(\{ {\bm y}_l \}_{l = 1}^{L} |\{ {\bm x}_l \}_{l=1}^{L})}_{\text{likelihood}} \underbrace{p(\{ {\bm x}_l  \}_{l=1}^{L})}_{\text{prior}}.
\end{aligned}
\end{equation}
\begin{figure*}[ht]
    \centering
    \includegraphics[width=0.7\textwidth]{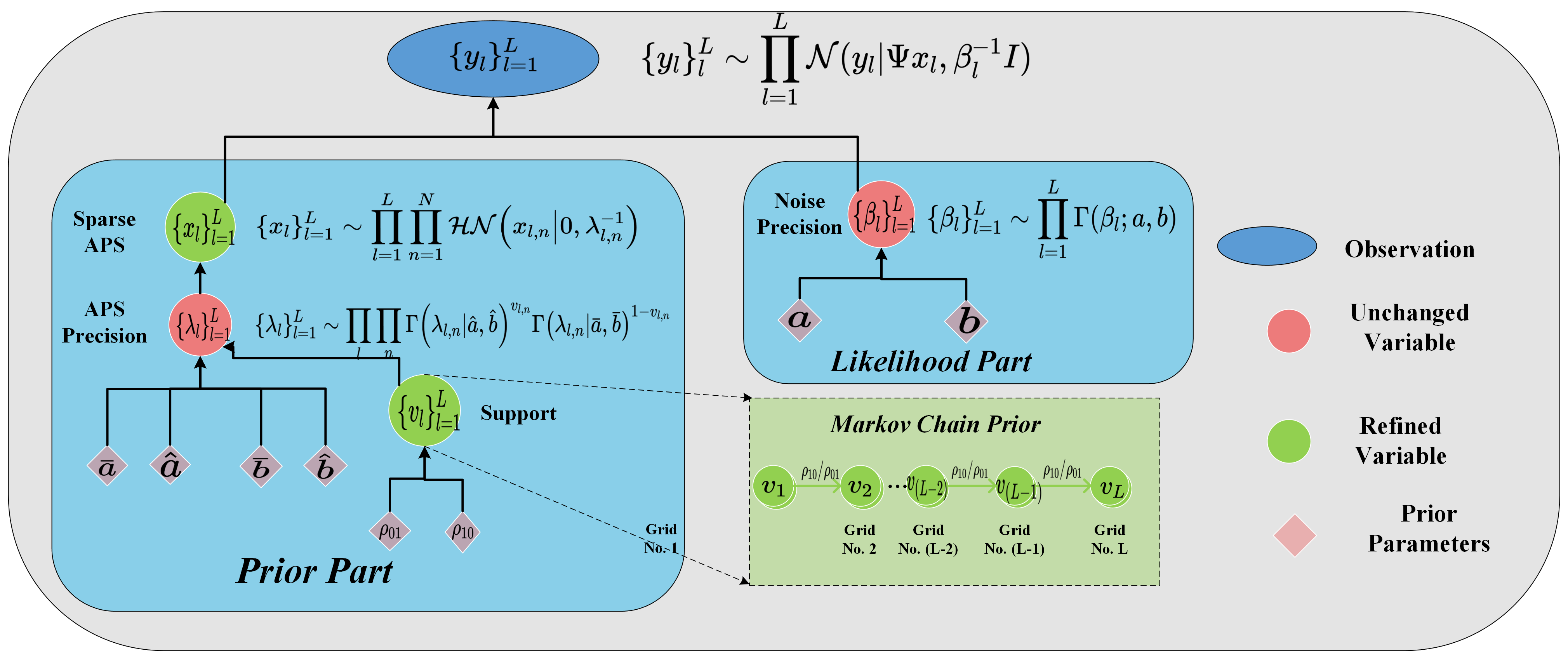}
    \caption{\centering  Illustration of Proposed Novel PGM of 3LHS VBI for Multi-grid LSCM: There are three latent variables, i.e., \textit{APS precision}, \textit{noise precision}, \textit{support} proposed to recover the structured sparse recovery problem in multi-grid LSCM.}
    \label{fig:3LHS}
\end{figure*}

\subsubsection{Likelihood Part}

Specifically, the latent variable of the likelihood part is usually the \textit{precision of the noise}, denoted as $\{\beta_l\}_{l=1}^L$. Then, based on (\ref{obs}), the likelihood can be represented by 
\begin{equation}
\begin{aligned}
&p(\{ {\bm y}_l \}_{l = 1}^{L} |\{ {\bm x}_l \}_{l=1}^{L})=\prod_{l=1}^L \int  \mathcal{N}({\bm y}_l|\bm{\Psi}{\bm x}_l, {\beta}^{-1}_l\bm{I}) d {\beta}_l,
\end{aligned}
\end{equation}
where $\mathcal{N}(\cdot|\bm{\Psi}{\bm x}_l, {\beta}^{-1}_l\bm{I})$ is the multivariate Gaussian probability density function (PDF)  with mean $\bm{\Psi}{\bm x}_l$ and covariance matrix ${\beta}^{-1}_l\bm{I}$. { Therefore the likelihood part has the Gamma hyper-prior
\begin{equation}
	p(\beta_{l})=\Gamma (\beta_{l};a,b), 
\end{equation}
where $\beta_l$ is the \textit{precision} of ${\bm n}_l$, and {we set $a, b \rightarrow 0$ to ensure the non-informative prior.}  }
\subsubsection{Prior Part}
{To characterize the  sparsity in $\{ {\bm x}_l \}_{l=1}^{L}$, we introduce the \textit{precision} $ \left\{ \bm \lambda_l \right\}_{l = 1}^{L}$, and the \textit{support} $\left\{  {\bm v}_l\right\}_{l = 1}^L $ as latent variables in prior part. This results in the following prior probabilistic model:
{\begin{align}
 \label{eq:px}
 &p(\{ {\bm x}_l \}_{l=1}^{L})\\
 	&= \int\int\left( \prod_{l=1}^{L} p\left( {\bm x}_l \vert {\bm \lambda}_l\right) p\left( {\bm \lambda}_l \vert {\bm v}_l\right) \right)\nonumber\\&\quad \cdot p\left( \left\{ {\bm v}_l  \right\}_{l = 1}^{L}  \right) d \left\{ \bm \lambda_l \right\}_{l = 1}^{L} d \left\{  {\bm v}_l\right\}_{l = 1}^L\nonumber,
 \end{align}\label{eq:priorfull}}
where we have $p\left( {\bm x}_l \vert {\bm \lambda}_l\right) =\prod _{n=1}^{N} \mathcal {N}\left(x_{l,n}\left|0,\lambda _{l,n}^{-1}\right.\right)$ with $\mathcal {N}\left(x_{l,n}\left|0,\lambda _{l,n}^{-1}\right.\right)$ the normal PDF to describe the  distribution of ${\bm x}_l$. {We also have the likelihood part of the \textit{support} $\eta\left( \{{\bm v_l}\}_{l=1}^L \right)=\prod_{l=1}^{L} p\left( {\bm \lambda}_l \vert {\bm v}_l\right) $, where $ p\left( {\bm \lambda}_l \vert {\bm v}_l\right)=\prod _{n}\Gamma \left(\lambda _{l,n}|\hat{a},\hat{b}\right)^{v_{l,n}}\Gamma \left(\lambda _{l,n}|\bar{a},\bar{b}\right)^{1-v_{l,n}} $with $\Gamma \left(\cdot|\hat{a},\hat{b}\right)$ being the PDF of Gamma random variable. The prior part of the \textit{support} $p\left( \left\{ {\bm v}_l  \right\}_{l = 1}^{L}  \right)= \prod_{l=1}^{L}p\left({\bm v}_l\right) $ is usually the PDF of $L$ independent $N$-dimensional Bernoulli random variables to characterize the sparsity of the \textit{support}.}}

 However, this existing design of prior in classic 3LHS VBI is not suitable for multi-grid LSCM mainly due to the following reasons: Firstly, the utilization of a normal PDF poses challenges in accurately modeling the APS ${\bm x}_l$ as it fails to account for the non-negative nature. This discrepancy between the PGM and real-world data introduces a significant gap, highlighting the need for alternative approaches that can effectively capture the non-negative characteristics inherent in ${\bm x}_l$; Secondly, the simplistic approach of employing naive independent Bernoulli prior of $\{ {\bm v}_l \}_{l=1}^{L}$ neglects the structured sparse pattern exhibited by APS across adjacent grids as depicted in  Fig. \ref{fig:System Model}, which underscores the need for a tailored prior design to model the sparsity inherent in such multi-grid scenario effectively.
\subsection{Proposed Prior for Multi-gird LSCM}

To mitigate the challenges discussed above, half-normal distribution and Markov chain prior are adapted to refine the prior component in the PGM, as illustrated in Fig. \ref{fig:3LHS}.

The detailed explanation of half-normal distribution and Markov chain prior is as follows.

\subsubsection{Half-normal Distribution}To address the challenge posed by the variation of sparse APS, we adopt a different approach by modifying the distribution of ${\bm x}_l$. Specifically, we define $p\left( {\bm x}_l \vert {\bm \lambda}_l\right)$ as $\prod _{n=1}^{N} \mathcal {HN}\left(x_{l,n}\left|0,\lambda _{l,n}^{-1}\right.\right)$, where $\mathcal {HN}\left(x_{l,n}\left|0,\lambda _{l,n}^{-1}\right.\right)$ represents the half-normal PDF. This adaptation enables us to accurately model the distribution of non-negative ${\bm x}_l$, thereby effectively addressing the variability observed in sparse APS.

\subsubsection{Markov chain prior}{For the issue in the variation of \textit{support},  we can adapt the  Markov chain prior \cite{chen2017structured}:
\begin{align}\label{markov prior0}
	p_M\left( \left\{ {\bm v}_l  \right\}_{l = 1}^{L}  \right) & =\prod _{n=1}^{N}\left(p_M\left(v_{1,n}\right)\prod _{l=2}^{L}p_M\left(v_{l,n}\left|v_{l-1,n}\right.\right)\right),  
\end{align}
where
\begin{equation}\label{markov prior}
	p_M\left(v_{l,n}\left|v_{l-1,n}\right.\right)={\begin{cases}\rho _{01}^{v_{l,n}}\left(1-\rho _{01}\right)^{1-v_{l,n}}, & v_{l-1,n}=0\\
			\rho _{10}^{1-v_{l,n}}\left(1-\rho _{10}\right)^{v_{l,n}}, & v_{l-1,n}=1 \end{cases}},  
\end{equation}
with $\rho _{01}=p_M(v_{l,n}=1 |v_{l-1,n}=0),$ and $\rho _{10}=p_M(v_{l,n}=0 |v_{l-1,n}=1)$ being the transition probability from the $l\!-\!1$-th grid to the $l$-th grid. This approach allows us to model the variation in \textit{support} across different grids effectively. }

{ Based on the above probabilistic model, classical VBI
updates the approximated conditional marginal posteriors $q(\{\bm x_l\}_{l=1}^L), q(\{\bm \lambda_l\}_{l=1}^L), q(\{\bm v_l\}_{l=1}^L)$ and $q(\{\bm \beta_l\}_{l=1}^L)$ in an alternative manner to obtain the MAP estimate of $\{\bm x_l\}_{l=1}^L$. }However, the correlation between adjacent grids in (\ref{markov prior}) hinders the closed-form calculation of the approximated conditional marginal posteriors of $\left\{  {\bm v}_l\right\}_{l = 1}^L$ and $\left\{  {\bm \lambda}_l\right\}_{l = 1}^L$, which forces researchers to develop solutions to approximate (\ref{markov prior}), such as adopting a sum-product message passing module for approximation \cite{liu2020robust}. Alternatively, solution in \cite{liu2020robust} is sensitive to the hyperparameter $\rho _{10}$ and $\rho _{01}$. In addition, the computation burden is still heavy due to the double-loop iteration in the algorithm where the inner loop executes the alternative update in classical VBI after receiving the approximates from the message-passing module and the outer loop keeps updating the message-passing approximation. Another factor contributing to the high computational complexity is the necessity for matrix inversion operations, particularly on ill-conditioned and large-scale matrices, as will be detailed later. {Therefore, we plan to propose an AMVB-GNN solution to address these issues to mitigate sensitivity to hyperparameters and enhance computation efficiency.

\subsection{Verification of Markov Chain Prior Channel Model}

 \begin{figure}[ht]
\centering
  \begin{subfigure}{0.45\textwidth}
   \centering
    \includegraphics[width=\textwidth]{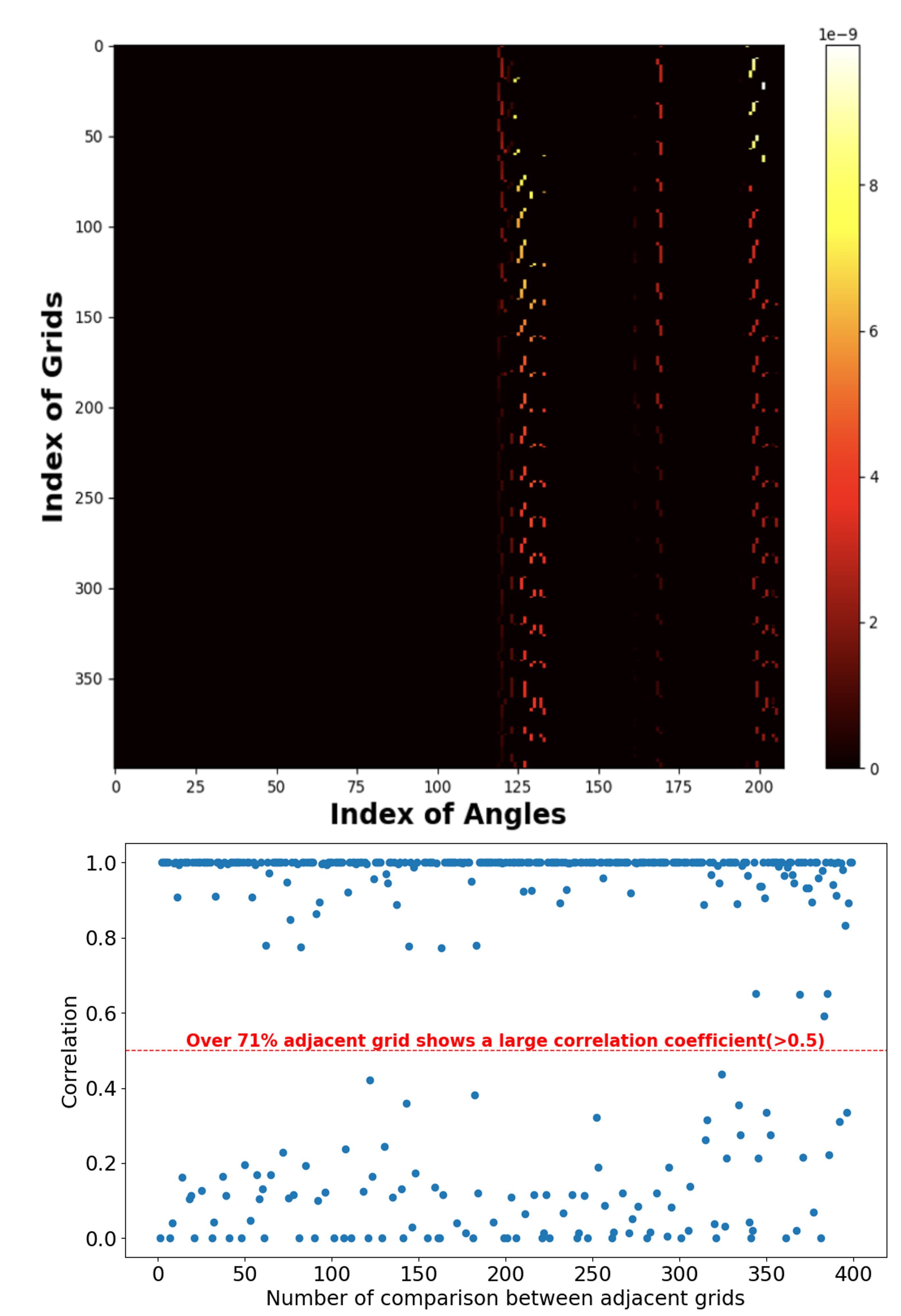}
    \caption{APSs spatial consistency and APSs correlation comparison}\label{aps1}
\end{subfigure}
\begin{subfigure}{0.42\textwidth}
\centering
    \includegraphics[width=\textwidth]{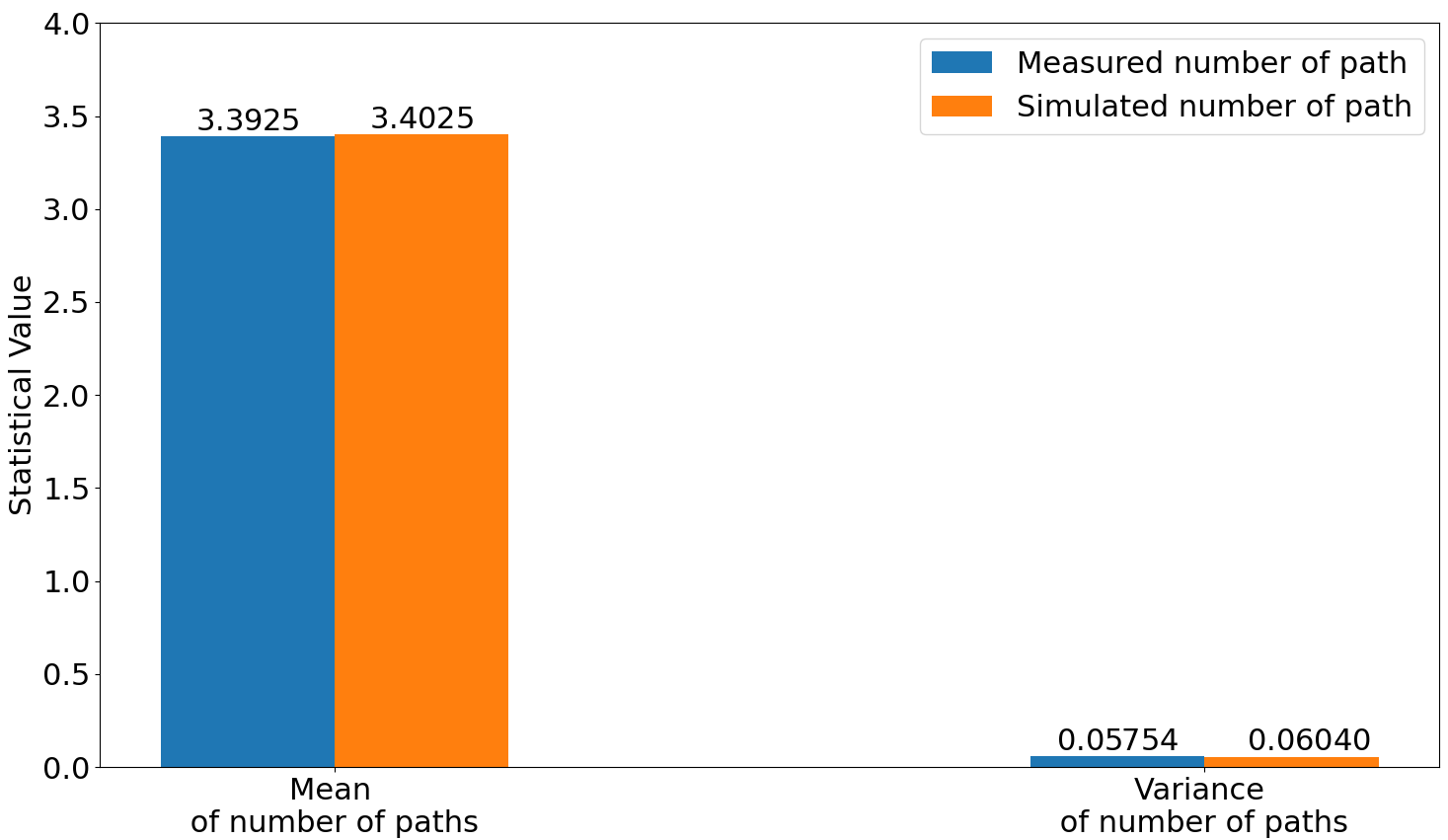}
    \caption{Statistical value of the number of paths comparison }\label{aps2}
\end{subfigure} 
  \caption{Illustration of results of three verification experiments of Markov chain prior channel model with $N=208, L=400$.}
\end{figure}
In practice, there are limited scatterers in the propagation environment. When several user antennas share some common scatterers, their angular domain channel vectors tend to have some common channel support w.r.t. spatial consistency in sub-6G MIMO wireless system within suburban area \cite{li2023csi}, which can be verified in the top of Fig. \ref{aps1} where the muti-grid APSs generated by a widely used real-world dataset in wireless communication, named after DeepMIMO \cite{alkhateeb2019deepmimo} show very similar supports among adjacent girds. In addition, the cosine similarity  \cite{sidorov2014soft} of adjacent grids in the bottom of Fig. \ref{aps1} also indicates a strong spatial consistency. 

Moreover, Fig. \ref{aps2} shows a typical empirical statistical value of the number of AoD paths extracted from the DeepMIMO, next to the simulated statistical value extracted from the proposed Markovian chain prior channel. It can be seen that the proposed Markovian chain prior channel yields good agreement with the practical wireless channels since the gap between the mean of the measured number of paths $3.3925$ and the mean of the simulated number of paths $3.4025$, and the gap between the variance of the measured number of paths $0.0575$ and the variance of the simulated number of paths $0.0528$ are small. Although the Markov chain prior channel is powerful, the choice of hyperparameters and a specific model is required. Even with a specific Markov chain prior channel model, its performance remains sensitive to the hyperparameters, leading to suboptimal results. In this paper, we propose a graph-based neural network to address this issue by avoiding the need for these hyperparameters.}

{
\section{Graph Representation Design}\label{sec:new}

\subsection{Importance of Graph Representation}

Designing a graph representation is essential for all kinds of GNN models \cite{wu2020comprehensive}. Specifically, in the multi-grid LSCM task, we need to design a graph topology to encode the correlational relationships among hidden variables in the Markov chain prior channel model. By representing the problem through a graph, these dependencies are inherently captured, allowing the corresponding GNN to learn and optimize without being overly dependent on manual tuning of hyperparameters, thus improving overall performance and robustness. Without this step, the GNN would lack the structural framework necessary to model and solve the problem effectively \cite{lee2020graph}. Therefore, in this work, we design the graph representation based on the relationship among hidden variables in VBI with the Markov chain prior, inspired by the factor graph\cite{loeliger2004introduction}.

\subsection{Heterogeneous Markovian Graph Representation}\label{sec:Graph_representation}
{To begin, we first propose a novel graph representation {that can efficiently capture the posterior marginal of the sparse \textit{support} $\left\{  {\bm v}_l\right\}_{l = 1}^L$ }, following
 the principle of Bayesian inference. In Bayesian inference,  both the prior and the likelihood of $\left\{  {\bm v}_l\right\}_{l = 1}^L$ are required for calculating the posterior marginal.  Therefore,  we can introduce two heterogeneous sets of vertices,$\mathcal{V}_A$ and $\mathcal{V}_B$,   to represent the prior and likelihood for each sparse \textit{support} in $\{{\bm v}_l\}_{l=1}^L$, which are defined by  $\left\{  p({\bm v}_l)\right\}_{l = 1}^L$ and $\left\{  \eta({\bm v}_l)\right\}_{l = 1}^L$, respectively.   The edges among the vertices  $\left\{  p({\bm v}_l)\right\}_{l = 1}^L\in \mathcal{V}_A$ can be naively obtained from the prior (\ref{markov prior}), indicating the dependency of the \textit{support} between adjacent grids. However, the dependency induced by (\ref{markov prior}) is unidirectional, which contradicts the fact that the sparse pattern of the APS from the $l$-th grid is related to APSs from both the $l\!-\!1$-th and $l\!+\!1$-th grids. Therefore, the transition probabilities should be symmetrical in both directions, which resulted in a bidirectional Markov graph representation of the prior as shown in Subgraph A of Fig. \ref{fig:total} (a).  The edges between vertices in $\mathcal{V}_A$ and $\mathcal{V}_B$ can be  obtained according to the independent likelihoods $\eta\left( \{{\bm v_l}\}_{l=1}^L \right)=\prod_{l=1}^{L} p\left( {\bm \lambda}_l \vert {\bm v}_l\right) $.  However, the potential dependency of \textit{APS precision} and \textit{support} among different grids should not be ignored. Hence, we use a fully connected heterogeneous bipartite graph to represent the relations between the likelihood and the prior, as shown in Subgraph B of Fig. \ref{fig:total} (a). Furthermore, the likelihood of $\{{\bm v}_l\}_{l=1}^L$ can be assumed as independent. {Hence}, there is no edge among the vertices  $\left\{ \eta({\bm v}_l)\right\}_{l = 1}^L\in \mathcal{V}_B$. In addition, to enable better generalization properties of GNN, we shatter each vertex for the $l$-th grid into $N$ homogenous vertices. Then, combining the graph representations of the prior and the likelihood, we can obtain the proposed HeteMarkov-Graph in Fig. \ref{fig:total} (b), }
\begin{figure}[htbp!]
\centering
\begin{subfigure}{0.35\textwidth}
    \includegraphics[width=\textwidth]{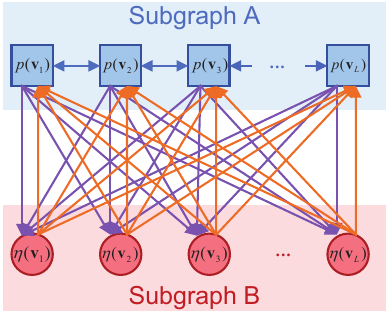}
    \caption{The bidirectional Markov graph for the prior $p(\left\{  {\bm v}_l\right\}_{l = 1}^L)$ and the fully connected  bipartite graph for the likelihood $\eta(\left\{ {\bm v}_l\right\}_{l = 1}^L)$.}
    \label{fig:totalfirst}
\end{subfigure}

\vspace{10pt}

\begin{subfigure}{0.35\textwidth}
    \includegraphics[width=\textwidth]{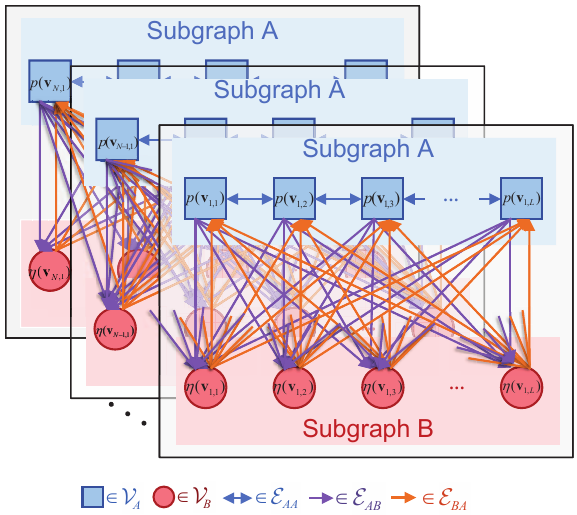}
    \caption{Illustration of the proposed HeteMarkov-Graph.}
    \label{fig:totalsecond}
\end{subfigure} 
 \caption{HeteMarkov-Graph.}
    \label{fig:total}
\end{figure}which is  represented by:
\begin{equation}\label{HeteMarkovGraph}
	\mathcal {G}_{HeteMarkov} =\left( \mathcal{V}_A , \mathcal{V}_B,\mathcal{E}_{AA},\mathcal{E}_{AB}, \mathcal{E}_{BA}\right),
\end{equation}
where the two sets of vertices are $\mathcal{V}_A=\{p({v}_{1,1}),\ldots,p({v}_{N,1}),\ldots,p({v}_{N,L})\}$ and $\mathcal{V}_B=\{\eta({v}_{1,1}),\ldots,\eta({v}_{N,1}),\ldots,\eta({v}_{N,L})\}$ with $\mathcal{V}=\{\mathcal{V}_A,\mathcal{V}_B\}$ and $|\mathcal{V}_A|=|\mathcal{V}_B|=LN$. $\mathcal{E}_{AA}$, $\mathcal{E}_{AB}$, and $\mathcal{E}_{BA}$ represent the sets of edges connecting vertices from Subgraph A to Subgraph A, Subgraph A to Subgraph B, and Subgraph B to Subgraph A, respectively. The sets of edges follow $|\mathcal{E}_{AA}|=N(L-1)$. $|\mathcal{E}_{AB}|=|\mathcal{E}_{BA}|=(LN)^2$. For the vertex $i$ in Subgraph A, $\mathcal{N}(i)_{AA}$ is the set of its neighbor connected via edges in  $\mathcal{E}_{AA}$ and $\mathcal{N}(i)_{AB}$ is the set of its neighbor connected via edges in  $\mathcal{E}_{AB}$. For the vertex $i$ in Subgraph B, $\mathcal{N}(i)_{BA}$ is the set of its neighbor connected via edges in  $\mathcal{E}_{BA}$. We have  $|\mathcal{N}(i)_{AB}|=|\mathcal{N}(i)_{BA}|=LN$, and for $i$ corresponding to $l=1$ or $l=L$ , $|\mathcal{N}(i)_{AA}|=1$, otherwise, $|\mathcal{N}(i)_{AA}|=2$. We also define the  adjacency matrix $\bm{A}\in\mathbb{B}^{2LN\times 2LN}$ as
\begin{equation}
\label{eqadj}
\bm{A}[i,j]=\left\{
\begin{aligned}
1 & , & \text{if the $j$-th element in $\mathcal{V}$ is} \\
\quad&&\text{in $\mathcal{N}_{AB}(i)\cup \mathcal{N}_{BA}(i)\cup\mathcal{N}_{AA}(i)$}, \\
0 & , &\text{otherwise}.
\end{aligned}
\right.
\end{equation}
}
\section{AMVB-GNN Design}\label{sec:4}

{\subsection{Insight of AMVB-GNN}
\begin{figure}[ht]
    \centering
    \includegraphics[width=0.5\textwidth]{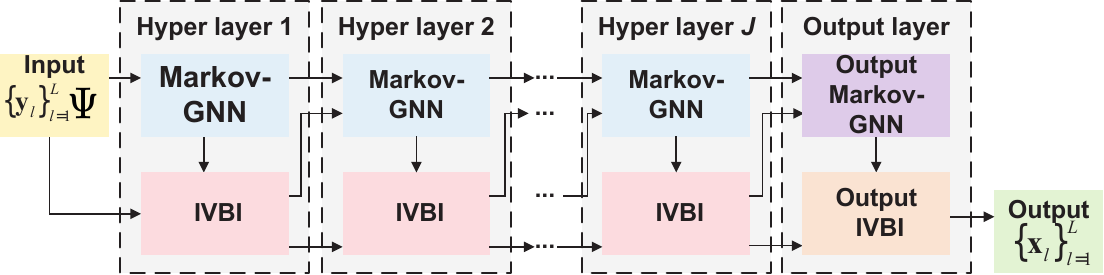}
    \caption{Overview of the AMVB-GNN architecture.}
    \label{fig:archi}
\end{figure}
To further enhance the performance of classic VBI for the multi-grid LSCM task, we propose the development of Markov-GNN, leveraging the HeteMarkov-Graph to capture potential dependencies among multiple grids. To accelerate the model for the multi-grid LSCM task, the AMVB-GNN framework aims to replace the traditional VBI’s matrix inversion bottleneck with a relaxation involving the inversion of a diagonal matrix and the use of a stochastic trace estimator\cite{girard1989fast,hutchinson1989stochastic}  optimized through the Conjugate Gradient Descent (CGD) method \cite{shewchuk1994introduction}. Furthermore, we intend to reduce the total iteration count by incorporating a deep unfolding scheme \cite{chowdhury2021unfolding}, which significantly enhances computational efficiency. To address the challenge of requiring large training datasets, we also design AMVB-GNN with a partial permutation equivalence property, promoting robust generalizability while minimizing dependency on extensive labeled data.

Generally, the proposed AMVB-GNN architecture comprises $J$ hyperlayers, with each hyperlayer interleaving an inverse-free VBI (IVBI) module and a Markov-GNN module, as shown in Fig. \ref{fig:archi}. The IVBI module is defined as a single iteration, wherein we alternately update the posterior marginal of $\{ {\bm x}_l \}_{l=1}^{L}$, $ \left\{ \bm \lambda_l \right\}_{l = 1}^{L}$, $\left\{  {\bm v}_l\right\}_{l = 1}^L$, and $\left\{  {\beta}_l\right\}_{l = 1}^L$ in an inverse-free manner. The proposed Markov-GNN is designed to generate the messages necessary for updating the posterior marginal of $\left\{  {\bm v}_l\right\}_{l = 1}^L$ and $\left\{  {\bm \lambda}_l\right\}_{l = 1}^L$, leveraging the ability of GNN to model the data dependency and capture the structured sparsity of the multi-grid LSCM \cite{qu2019gmnn}.}

\subsection{Proposed AMVB-GNN}\label{sec:MARKOVGNN}
In the architectural overview of AMVB-GNN depicted in Fig. \ref{fig:archi}, two principal modules stand out, { 
i.e.,} the Markov-GNN module and the IVBI module. We will now provide a detailed exposition of each module individually.
\subsubsection{Markov-GNN Module in AMVB-GNN}
{ Given that GNNs integrate node feature information with the graph topology by recursively propagating neural messages along the edges of the input graph, the design of node features is necessary in addition to the graph structure outlined by the preceding HeteMarkov-Graph in Section \ref{sec:Graph_representation}. }Therefore, we  introduce the feature vectors $\bm{\omega}_A\in \mathbb{R}^{LN} $ and $\bm{\omega}_B\in \mathbb{R}^{LN}$  associated with the vertices in $\mathcal{V}_A$ and $\mathcal{V}_B$, respectively.  Since $\left\{ {\bm v}_l \right\}_{l = 1}^{L}$ are binary random variables, using the standard mean-field approximation \cite{fox2012tutorial}, the conditional marginal posterior can be  approximated by the product of Bernoulli distributions,
{{
    \begin{equation}\label{zeta}
    \begin{aligned}
     & q(\left\{ {\bm v}_l \right\}_{l = 1}^{L} )
        =\prod_{l=1}^L\prod_{n=1}^N(\zeta_{n,l})^{v_{n,l}}(1- \zeta_{n,l})^{1-v_{n,l}},
    \end{aligned}
    \end{equation} where $ \zeta_{n,l}$ is the probability of $v_{n,l}=1$. Inspired by (\ref{zeta}), we assign the  $\bm{\omega}_B[(l-1)N+n]$ as $ \zeta_{n,l}$, which is calculated from the local likelihood information and the message passed from the prior vertices in $\mathcal{V}_A$. Similarly,  $\bm{\omega}_A[(l-1)N+n]=\tilde \zeta_{n,l}$, which is calculated from the local prior information and the message passed from the likelihood vertices in $\mathcal{V}_B$.
}   
    
    Then, we discuss the operations in the Markov-GNN module, following the design principles outlined in \cite{shen2022graph}. To address the aggregation of three heterogeneous sets of edges and update the features of two heterogeneous sets of vertices in Fig. \ref{fig:total}, we propose two different graph convolution operators in each layer $k$ of the Markov-GNN to capture relevant information effectively. Overall, the update rule of the Markov-GNN module is expressed in Algorithm \ref{alg:Markov-GNN},\footnote{In this paper, we adopt GNN with $K=2$, and set three different kinds of learnable weights as $W^{(0)} \in \mathbb R^{1\times2}$, $W^{(1)} \in \mathbb R^{2\times1}$, $b^{(0)} \in \mathbb R^{2}$ and $b^{(1)} \in \mathbb R^{1}$.} where { $c^{AA}_{ij}=\sqrt{|\mathcal{N}(i)_{AA}||\mathcal{N}(j)_{AA}|}$, $c^{AB}_{ij}=\sqrt{|\mathcal{N}(i)_{AB}||\mathcal{N}(j)_{BA}|}$, and $c^{BA}_{ij}=\sqrt{|\mathcal{N}(i)_{BA}||\mathcal{N}(j)_{AB}|}$ }in line 8, 9 and 11 is the product of the square root of degrees of vertices $i$ and $j$. $\bm{\sigma}(\cdot)$ is the ReLU activation function. $(W^{(k)}_{AA},b^{(k)}_{AA})$, $(W^{(k)}_{AB},b^{(k)}_{AB})$ and $(W^{(k)}_{BA},b^{(k)}_{BA})$ are three different kinds of learnable weights and bias of the $k$-th layer.

\begin{algorithm}[htbp]
\caption{Markov-GNN Module}
\label{alg:Markov-GNN}
\begin{algorithmic}[1]
\Require $\{{\bm\zeta}_{l}\}_{l=1}^{L}, \{\tilde{\bm\zeta}_{l}\}_{l=1}^{L},$
\Ensure $\{{\bm\zeta}_{l}\}_{l=1}^{L},, \{\tilde{\bm\zeta}_{l}\}_{l=1}^{L},$
\For{all $(l,n)\in[L]\times[N]$ in parallel}
    \State $i=(l-1)N+n$
    {
    \State $\bm{\omega}_A[i]=\tilde \zeta_{n,l}$, $\bm{\omega}_B[i]=\zeta_{n,l}$}
    \State $\bm{\omega}^{(0)}_A[i]=\bm{\omega}_A[i]$, $\bm{\omega}^{(0)}_B[i]=\bm{\omega}_B[i]$
\For{$k=0,\ldots,K-1$}
        \State $\bm{\omega}^{(k+1)}_A[i]=$
        \State
        $\quad \quad\bm{\sigma}\left(b^{(k)}_{AA}+\sum_{i^{\prime}\in \mathcal{N}_{AA}(i)}\frac{1}{c_{ii^{\prime}}^{AA}}\bm{{\omega}_A}^{(k)}[i^{\prime}]W_{AA}^{(k)}\right)$
        \State
        $\quad \quad+\bm{\sigma}\left(b^{(k)}_{AB}+\sum_{i^{\prime}\in \mathcal{N}_{AB}(i)}\frac{1}{c_{ii^{\prime}}^{AB}}\bm{{\omega}_B}^{(k)}[i^{\prime}]W_{AB}^{(k)}\right)$
        \State $\bm{\omega}^{(k+1)}_B[i]=$
        \State
        $\quad \quad\bm{\sigma}\left(b^{(k)}_{BA}+\sum_{i^{\prime}\in \mathcal{N}_{BA}(i)}\frac{1}{c_{ii^{\prime}}^{BA}}\bm{\omega}^{(k)}_A[i^{\prime}]W^{(k)}_{BA}\right)$
    \EndFor
    \State $\bm{\omega}^*_A[i]=\bm{\omega}^{(K)}_A[i]$, $\bm{\omega}^*_B[i]=\bm{\omega}^{(K)}_B[i]$
    \State $\zeta_{n,l}=\bm{\omega}_B^*[i]$, $\tilde\zeta_{n,l}=\bm{\omega}_A^*[i]$
\EndFor
\end{algorithmic}
\end{algorithm}

 Benefiting from the HeteMarkov-Graph that captures the dependency of the prior and likelihood among all grids, the  Markov-GNN can efficiently learn the structured sparsity among different grids from the beam-wise RSRP and is robust to hyper-parameters $\rho_{01}$ and $\rho_{10}$.

 \subsubsection{IVBI Module in AMVB-GNN}\label{Inverse_VBI}
To mitigate the double-loop iterations in \cite{liu2020robust}, we interleave the Markov-GNN module with the VBI, where the classical VBI sequentially updates {conditional marginal posteriors} of  $\bm{x}$, $\bm  \lambda$, $\bm v$, and $\bm  \beta$ after receiving the output of the Markov-GNN module. 
However, updating the statistics of $\bm x$ in the classic VBI framework can be very computationally expensive. Specifically, the posterior distribution $q\left( {\bm x_l} \right)$ is expressed as
{
\begin{align}
	\text{ln}q\left( {\bm x}_l \right) 
        &{\propto} -\frac{1}{2}{\bm x}_l^\textnormal{T}\left( \left\langle \beta_l \right\rangle {\bm \Psi}^\textnormal{T} {\bm \Psi}+ \text{diag}(\left\langle \bm \lambda_l \right\rangle) \right){\bm x}_l\nonumber \\
        &\quad\quad +{\bm x}_l^\textnormal{T} \left\langle \beta_l \right\rangle  {\bm \Psi}^\textnormal{T}  {\bm y}_l\nonumber \\
        &=-\frac{1}{2}{\bm x}_l^\textnormal{T}{\bm \Sigma}_l^{-1} {\bm x}_l+{\bm x}_l^\textnormal{T}{\bm \Sigma}_l^{-1}\tilde{\bm \mu}_l, 
\label{eq: posterior1}\end{align}
}
where 
\begin{align}
{\bm \Sigma}_l &= \left( \operatorname{diag}(\left\langle \bm \lambda_l \right\rangle) + \left\langle \beta_l \right\rangle {\bm \Psi}^{T}{\bm \Psi}\right)^{-1}, \label{eq: posterior22} \\
	{\bm \mu}_l &= \left\langle \beta_l \right\rangle {\bm \Sigma}_l{\bm \Psi}^{T}{\bm y}_l. \label{eq: posterior11}
\end{align} 
{The desired closed-form outcomes (\ref{eq: posterior22}) and (\ref{eq: posterior11}) involve high computational complexity due to direct inversion operations. As a result, we can reformulate the original combined problem into two decoupled problems concerning ${\bm \mu}_l $ and ${\bm \Sigma}_l$.

Since ${\bm \mu}_l$ is the product of an inverse matrix and known vector, it can be regarded as solutions of :
\begin{align}\label{probmu}
	\min_{{\bm \nu}_l}\left( \frac{1}{2}{\bm \nu}_l^\textnormal{T}{\bm \Lambda}{\bm \nu}_l-{\bm \nu}_l^\textnormal{T} {\bm b} \right),
\end{align}
where $\bm \Lambda \triangleq  {\bm \Sigma}_l^{-1} =\left\langle \beta_l \right\rangle {\bm \Psi}^\textnormal{T} {\bm \Psi}+ \text{diag}(\left\langle \bm \lambda_l \right\rangle)$ and $\bm b \triangleq \left\langle \beta_l \right\rangle  {\bm \Psi}^\textnormal{T}  {\bm y}_l $. 
Note that Problem (\ref{probmu}) is smooth and convex. Therefore, the gradient-based method can naively be adopted. However, since ${\bm \Psi}\in \mathbb{R}^{M\times N}$ has many parallel columns and $N\ll M$, $\bm \Lambda$  is ill-conditioned when $\bm \lambda_l $ is small. Simple gradient descent (GD) may suffer from slow convergence. Therefore, we adopt the CGD method \cite{shewchuk1994introduction} to accelerate the convergence since the descent direction of CGD accommodates the geometry of the objective function better than GD and can be refined by preconditioners to mitigate the ill-condition issue \cite{7868573}. The calculation of ${\bm \mu}_l$ using CGD  is illustrated in Algorithm \ref{alg:mu}.\footnote{At $k=0$, set $\beta^{(0)}=0$ directly, giving $\bm p^{(0)}=\bm g^{(0)}$. At any step with $\bm g^{(k)}=\bm 0$, return the current iterate before computing any quotient.}

\begin{algorithm}[htbp]
\caption{Optimized Conjugate Gradient Descent Method (Opt-CGD)}
\begin{algorithmic}[1]
\Require $\bm \Lambda$, ${\bm b}$
\Ensure ${\bm \mu}_l$
\State \textbf{Initialization}:
\State Initialize variables: ${\bm \mu}_l^{(0)}\in \mathbb R^{N}$, $\bm p^{(-1)}=\bm 0$, $\bm d^{(-1)}=\bm 0$
\State Calculate the initial variable $\bm g$: $\bm g^{(0)}=\bm \Lambda{\bm \mu}_l^{(0)}-\bm b$ \Comment{Initial gradient of the quadratic function}
\For{$k = 0,1,2,\dots,K-1$}
    \State $\beta^{(k)}=-\frac{ \bm g^{(k)}\odot  \bm d^{(k-1)} }{ \bm p^{(k-1)} \odot  \bm d^{(k-1)}  }$\Comment{Compute the conjugate gradient coefficient}
    \State $\bm p^{(k)}=\bm g^{(k)}+\beta^{(k)}\bm  p^{(k-1)}$\Comment{Update the direction vector}
    \State $\bm d^{(k)}=\bm \Lambda\bm p^{(k)}$\Comment{Compute the auxiliary direction vector}
    \State $\alpha^{(k)}=\frac{\bm p^{(k)}\odot \bm g^{(k)}}{ \bm p^{(k)}\odot \bm d^{(k)} }$\Comment{Compute the step size}
    \State ${\bm \mu}_l^{(k+1)}={\bm \mu}_l^{(k)}-\alpha^{(k)}\bm p^{(k)}$\Comment{Update the solution vector}
    \State $\bm g^{(k+1)}=\bm g^{(k)}-\alpha^{(k)} \bm d^{(k)}$ \Comment{Update the gradient}
\EndFor
\State \Return{${\bm \mu}_l={\bm \mu}_l^{(K)}$}\Comment{Return the final solution}
\end{algorithmic}\label{alg:mu}
\end{algorithm}

{{ However, in the following updating the statistics of $\bm \beta$ step, it heavily depends on the precision of ${\bm \Sigma}_l$. Specifically, the posterior distribution $q(\beta_l)$ can be derived in closed form $\left\langle \beta_{l} \right\rangle=\frac{\tilde c_l}{\tilde d_l}$, where $\tilde{c}_l = a + \frac{M}{ 2}$ and $\tilde{d}_l = b+ \Vert  {\bm y}_l - {\bm \Psi}{\bm \mu}_{l}\Vert_2^2 + \operatorname{tr}\left( {\bm \Psi}{\bm \Sigma}_l {\bm \Psi}^\textnormal{T}  \right)$. Note that $\tilde{d}_l$ heavily depends on ${\bm \Sigma}_l$. Then we can follow the Girard–Hutchinson (GH) stochastic trace estimator \cite{girard1989fast,hutchinson1989stochastic} to avoid inversion but achieve good results here. When ${\bm \Psi} {\bm \Sigma}_l {\bm \Psi}^\textnormal{T} $ is the square input matrix, the GH trace of it can be estimated by a Monte Carlo method in 
\begin{align}
    \operatorname{tr}^{\text{GH}}\left( {\bm \Psi} {\bm \Sigma}_l {\bm \Psi}^\textnormal{T}  \right)=\frac{1}{P}\sum_{p=1}^P\bm w_p^{\textnormal T}{\bm \Psi} {\bm \Sigma}_l {\bm \Psi}^\textnormal{T}\bm w_p,
\end{align} 
where $\bm w_p\in\mathbb R^M$ is an $M$-dim isotropic random vector whose each element follows the normal distribution and $P$ is the total number of Monte Carlo simulations. Similarly, the partial results ${\bm \nu}_p={\bm \Sigma}_l {\bm \Psi}^\textnormal{T}\bm w_p$ of the $p$-th Monte Carlo simulations can be calculated by solving
\begin{align}\label{pro}
	\min_{{\bm \nu}_p}\left( \frac{1}{2}{\bm \nu}_p^\textnormal{T}{\bm \Lambda}{\bm \nu}_p-{\bm \nu}_p^\textnormal{T} {\bm e}_p \right),
\end{align} where $\bm e_p={\bm \Psi}^\textnormal{T}\bm w_p$, which can also be solved by CGD illustrated in Algorithm \ref{alg:mu} with input $\bm b=\bm e_p$. Then the final $\tilde{d}_l$ without any inversion operations can be derived:
\begin{align}
    \tilde{d}_l=b+\|\bm y_l-\bm\Psi\bm \mu_l\|_2^2+\frac{1}{P}\sum_{p=1}^P\bm w_p^{\textnormal{T}}\bm \Psi \bm \nu_p.
\end{align} Meanwhile the ${\bm \Sigma}_l$ in remaining part is approximated by $\tilde{\bm \Sigma}_l ={\text{diag}(\bm \Lambda)}^{-1}$. 

According to the calculation of the number of floating point operations (FLOPs) in \cite{hunger2005floating} and \cite{alameddin2019toward}, the computational complexity of inversion of diagonalization is just \( \mathcal O(1) \). Meanwhile, in practice, \( K \) is often a relatively small constant related to the problem's condition number and $P\ll N$, leading to a computational complexity of \( \mathcal O(N^2) \) or \( \mathcal O(P\cdot K \cdot N^2) \) FLOPs of solving Problem (\ref{pro}) for $P$ times by CGD method, which is usually much lower than direct methods like Gaussian elimination \( \mathcal O(N^3) \) FLOPs where $N$ is the size of the given matrix.} 

Finally, the inverse-free VBI (IVBI) module is obtained in Algorithm \ref{alg:VBI Module},
\begin{algorithm}[htbp]
\caption{IVBI Module}
\begin{algorithmic}[1]
\Require ${\bm y}_l,\bm \Psi,{\bm\zeta}_{l}, \tilde{\bm\zeta}_{l},\left\langle {\bm \lambda}_{l} \right\rangle,\left\langle \beta_{l} \right\rangle,\{\bm w_p\}_{p=1}^P$
\Ensure ${{\bm \mu}_{l},\bm{\zeta}}_{l},\bm{\tilde\zeta}_{l},\left\langle {\bm \lambda}_{l} \right\rangle,\left\langle \beta_{l} \right\rangle$
\State \textbf{Update $\bm{x}$}: 
update ${\bm x}_{l}$ using: ${\bm \mu}_{l}\! =\! \textbf{Opt-CGD}\left(\bm \Lambda, \bm b\right)$ and \par $\tilde{\bm \Sigma}_l={\text{diag}(\bm \Lambda)}^{-1}$, where 
\par $\bm \Lambda \triangleq \left\langle \beta_l \right\rangle {\bm \Psi}^\textnormal{T} {\bm \Psi}+ \text{diag}(\left\langle \bm \lambda_l \right\rangle)$ and $\bm b \triangleq \left\langle \beta_l \right\rangle  {\bm \Psi}^\textnormal{T}  {\bm y}_l $

\State \textbf{Update $\bm  \lambda$}: update ${\bm \lambda}_{l}$ using: $\left\langle {\bm \lambda}_{l} \right\rangle = \frac{\tilde{\bm a}_{l}}{\tilde {\bm b}_{l}}$, where \par$\tilde{\bm a}_{l}=\tilde{\bm \zeta}_{:,l} \hat a+\left(1-\tilde{\bm \zeta}_{:,l}\right)\bar a +0.5$ and \par$\tilde {\bm b}_{l}=\tilde{\bm \zeta}_{:,l} \hat b +\left(1-\tilde{\bm \zeta}_{:,l}\right) \bar b+0.5\left(\text{diag}(\tilde{\bm \Sigma}_l)+{\bm\mu}_{l}^2\right)$
\State \textbf{Update $\bm v$}: update $\tilde{\bm\zeta}_{:,l}$ using: $\tilde{\bm \zeta}_{:,l}=\frac{S_1}{S_1+S_0}$, where \par$S_1={\bm \zeta} _{:,l}\frac{\left(\hat{b}\right)^{\hat{a}}}{\gamma \left(\hat{a}\right)}e^{\left(\hat{a}-1\right)  \psi \left(\tilde{\bm a}_{l}\right)-\ln \left(\tilde{\bm b}_{l}\right) -\hat{b}\frac{\tilde {\bm a}_{l} }{ \tilde {\bm b}_{l}}}$ and \par$S_0=(1-{\bm\zeta} _{:,l})\frac{\left(\bar{b}\right)^{\bar{a}}}{\gamma \left(\bar{a}\right)}e^{\left(\bar{a}-1\right)  \psi \left(\tilde{\bm a}_{l}\right)-\ln \left(\tilde{\bm b}_{l}\right) -\bar{b}\frac{\tilde {\bm a}_{l} }{ \tilde{\bm b}_{l}}}$.
\State \textbf{Update $\bm  \beta$}: update $\beta_{l}$ by:$\left\langle \beta_{l} \right\rangle=\frac{\tilde c_l}{\tilde d_l}$, where $\tilde{c}_l = a + \frac{M}{ 2}$
\par 
\For{ all $p = 1,2,\dots,P$}
    \State ${\bm e}_p=\bm \Psi^{\textnormal{T}}\bm w_p$
    \State $\bm \nu_p = \textbf{Opt-CGD}(\bm \Lambda,{\bm e}_p)$
\EndFor
\par and $\tilde{d}_l=b+\|\bm y_l-\bm\Psi\bm \mu_l\|_2^2+\frac{1}{P}\sum_{p=1}^P\bm w_p^{\textnormal{T}}\bm \Psi \bm \nu_p$.
\end{algorithmic}\label{alg:VBI Module}
\end{algorithm}
where $\gamma(\cdot)$ is the Gamma function and {$\left\langle \cdot \right\rangle$ represents expectation over given variables}. Specifically, for positive integers $n$, $\gamma(n)=(n-1)!$, $\psi(\cdot)$ is Digamma function: $\psi(z)=\frac{d}{dz}\text{ln}\gamma(z)=\frac{{\gamma(z)}^{`}}{\gamma(z)}$, $\hat{a}$, $\hat{b}$, $\bar{a}$, $\bar{b}$, $a$, and $b$ are hyperparameters in the Gamma distribution of the prior and likelihood presented in Section \ref{sec:3}.

{Then, borrowing the idea of algorithm unfolding \cite{monga2021algorithm}, we concatenate $J$-hyper-layer AMVB-GNN with $J=2$ to mitigate the complexity caused by the double-loop in existing VBI method \cite{liu2020robust}.} The overall forward data path of AMVB-GNN is presented in Algorithm \ref{alg:MVB-GNN}. Slightly different from general Markov-GNN, the  Output Markov-GNN module only updates $\bm{\omega}^*_A$ to produce $\tilde{\bm \zeta}$. The Output IVBI module skips the step of \textbf{Update $\bm v$} in the IVBI module followed by an additional  \textbf{Update $\bm x$} step to produce the final outputs.  These designs aim to improve the efficiency of the architecture. 

\begin{algorithm}[htbp]
\caption{Forward datapath of AMVB-GNN}
\label{alg:MVB-GNN}
\begin{algorithmic}[1]
\Require $\{{\bm y}_l\}_{l=1}^L$,  ${\bm \Psi}$
\Ensure $\{{\hat{\bm x}}_l\}_{l=1}^L=\{{\bm\mu}_l\}_{l=1}^L$
\State \textbf{Initialization}:
\State Initialize parameters and hyperparameters:  
    ${\bm\xi}=\{\hat a, \bar a, \hat b, \bar b, a, b, \{\bm w_p\}_{p=1}^{P}\in \mathbb R^{P\times M}\}$, 
    ${\tilde {\bm a}\in \mathbb R^{N\times L}}$, 
    $\tilde {\bm b}\in \mathbb R^{N\times L},$
    ${\tilde {\bm c}\in \mathbb R^{1\times L}}$, 
    ${\tilde {\bm d}\in \mathbb R^{1\times L}}$, 
\State Initialize latent variables: 
    $\{\langle\beta_{l}\rangle=\frac{{\tilde c}_l}{ {\tilde d}_l}\}_{l=1}^L$, 
    $\{\langle\bm{\lambda}_{l}\rangle=\frac{\tilde{\bm a}_{:,l} }{\tilde {\bm b}_{:,l}}\}_{l=1}^L$, 
    ${\bm \zeta} \in \mathbb R^{N\times L}$, 
    $\tilde{\bm \zeta} \in \mathbb R^{N\times L}$
\For{all $l\in[L]$ in parallel}
    \For{hyper layer $j=1,2$}
        \State $\left(\{{\bm\zeta}_{l}\}_{l=1}^{L}, \{\tilde{\bm\zeta}_{l}\}_{l=1}^{L} \right)=$\par
            \textbf{Markov-GNN Module}$\left(\{{\bm\zeta}_{l}\}_{l=1}^{L}, \{\tilde{\bm\zeta}_{l}\}_{l=1}^{L} \right)$
        \State $\left({\bm\zeta}_{l},\tilde{\bm\zeta}_{l},\left\langle {\bm \lambda}_{l} \right\rangle,\left\langle \beta_{l} \right\rangle \right)=$\par
            \textbf{IVBI Module}$\left({\bm y}_l,\bm \Psi,{\bm\zeta}_{l}, \tilde{\bm\zeta}_{l}, \langle {\bm \lambda}_{l} \rangle,\langle \beta_{l} \rangle,{\bm\xi}\right)$
    \EndFor
    \State $\{\tilde{\bm\zeta}_{l}\}_{l=1}^{L} = $
    \State$\quad$\textbf{Output Markov-GNN Module} $\left(\{{\bm\zeta}_{l}\}_{l=1}^{L}, \{\tilde{\bm\zeta}_{l}\}_{l=1}^{L} \right)$
    \State $\left({\bm \mu}_{l}\right) =$ 
    \State\textbf{Output IVBI Module}$ \left({\bm y}_l,\bm \Psi, \tilde{\bm\zeta}_{l}, \left\langle {\bm \lambda}_{l} \right\rangle,\left\langle \beta_{l} \right\rangle,{\bm\xi}\right)$
\EndFor
\State \Return{$\{{\hat{\bm x}}_l\}_{l=1}^L=\{{\bm\mu}_l\}_{l=1}^L$}
\end{algorithmic}
\end{algorithm}

\section{Properties of AMVB-GNN}\label{sec:5}
\subsection{Permutation Equivariance}
{
We first show that AMVB-GNN satisfies the permutation equivariance (PE) property among discretized grids in the following Proposition \ref{thm:prop1} and Theorem \ref{thm:thm1}.

}

{
\begin{prop}\label{thm:prop1}[\textit{Partial Permutation Equivariance in Markov-GNN Module}]
    Let the input of Markov-GNN in the $j$-th hyper layer be $\bm{\Omega}^{j}=[(\bm{\Omega}_B^{j})^{\textnormal{T}},\allowbreak (\bm{\Omega}_A^{j})^{\textnormal{T}}]^{\textnormal{T}}=[({\bm\zeta}^{j}_{1})^\textnormal{T},\ldots,\allowbreak ({\bm\zeta}^{j}_{L})^\textnormal{T},\allowbreak (\tilde{\bm\zeta}^{j}_{1})^\textnormal{T},\ldots,\allowbreak (\tilde{\bm\zeta}^{j}_{L})^\textnormal{T}]^\textnormal{T}$ and the output be $\bm{\Omega}^{j+1/2}=[(\bm{\Omega}_B^{j+1/2})^{\textnormal{T}},\allowbreak (\bm{\Omega}_A^{j+1/2})^{\textnormal{T}}]^{\textnormal{T}}=[({\bm\zeta}^{j+1/2}_{1})^\textnormal{T},\ldots,\allowbreak ({\bm\zeta}^{j+1/2}_{L})^\textnormal{T}, (\tilde{\bm\zeta}^{j+1/2}_{1})^\textnormal{T},\ldots,\allowbreak (\tilde{\bm\zeta}^{j+1/2}_{L})^\textnormal{T}]^\textnormal{T} $, where $\bm{\Omega}_B^{j}=[({\bm\zeta}^{j}_{1})^\textnormal{T},\ldots,\allowbreak ({\bm\zeta}^{j}_{L})^\textnormal{T}]^{\textnormal{T}},\;\bm{\Omega}_A^{j}=[(\tilde{\bm\zeta}^{j}_{1})^\textnormal{T},\ldots,\allowbreak (\tilde{\bm\zeta}^{j}_{L})^\textnormal{T}]^\textnormal{T}$ with ${\bm\zeta}^{j}_{l}=[{\zeta}^{j}_{1,l},\ldots,\allowbreak {\zeta}^{j}_{n,l},\ldots,\allowbreak {\zeta}^{j}_{N,l}]^{T}$ and ${\tilde{\bm\zeta}}^{j}_{l}=[\tilde{{\zeta}}^{j}_{1,l},\ldots,\allowbreak \tilde{{\zeta}}^{j}_{n,l},\ldots,\allowbreak \tilde{{\zeta}}^{j}_{N,l}]^{T}$.
    Then, considering the mapping of Markov-GNN in the $j$-th hyper layer as $\Phi_1:(\bm{\Omega}^{j},\bm{A})\mapsto  \bm{\Omega}^{j+1/2}$ where $\bm{A}$ is the adjacency matrix of HeteMarkov-Graph defined in (\ref{eqadj}), we have
\begin{equation} \label{eq:permuMarkovGnn}
\begin{aligned}
    \bm{\Pi}^\textnormal{T}\Phi_1 (\bm{\Pi}   \bm{\Omega}^{j}, \bm{\Pi}  \bm{A}\bm{\Pi} ^\textnormal{T})=\bm{\Omega}^{j+1/2},
\end{aligned}
\end{equation}
where $\bm{\Pi}$ is the permutation matrix induced by the same grid permutation $q$ within the two heterogeneous sets of vertices $\mathcal V_A$ and $\mathcal V_B$. For any permutation $q$ of $[L]$, let $\bm Q\bm e_l=\bm e_{q(l)}$, $\bm\Pi^x=\bm Q\otimes\bm I_N$, and $\bm\Pi=\operatorname{diag}(\bm\Pi^x,\bm\Pi^x)$ in $(B,A)$ order.
\end{prop} 
\begin{proof}
See Appendix. \ref{app:proofprop1}
\end{proof}

\begin{theorem}\label{thm:thm1}[\textit{Partial Permutation Equivariance Property of AMVB-GNN}]
 Consider AMVB-GNN as a mapping on the  HeteMarkov-Graph which can be represented by $\Phi:(\bm{r},\bm{A})\mapsto \bm{\chi}$ where $\bm{r}=[\bm{y}_1^\textnormal{T},\ldots,\bm{y}_L^\textnormal{T}]^\textnormal{T}$, $\bm{\chi}=[\hat{\bm{x}}_1^\textnormal{T},\ldots,\hat{\bm{x}}_L^\textnormal{T}]^\textnormal{T}$, and $\bm{A}$ is the adjacency matrix of HeteMarkov-Graph defined in (\ref{eqadj}). Then, we have
    \begin{equation} \label{eq:permuMVBGNN}
\begin{aligned}
   (\bm\Pi^x)^\top  \Phi(\bm{\Pi}^r   \bm{r}, \bm{\Pi}  \bm{A}\bm{\Pi} ^\textnormal{T})= \bm{\chi},
\end{aligned}
\end{equation}
where $\bm\Pi$ and $\bm\Pi^x$ are as in Proposition~\ref{thm:prop1}. $\bm{\Pi}^{r}=\bm Q\otimes\bm I_M$ is the corresponding permutation matrix that permutes the input $\bm r$. The dictionary $\bm\Psi$ is common to all grids. All grid-indexed initial values follow the same permutation.
\end{theorem}
\begin{proof}
    See Appendix.\ref{app:proofthm1}
\end{proof}
{
 Such an analysis assumes that the ordering of grids does not impact the model's performance. This is due to the fact that rearranging the grids merely reshuffles the columns of the RSRPs input
$\bm r$ and entails the corresponding permutation of the APS 
$\bm{\chi}$. Moreover, this property helps AMVB-GNN to simplify the training process and reduce training time when compared to traditional MLPs and CNNs. Unlike MLPs and CNNs, where data augmentation is necessary to achieve comparable performance, all permutations of each training sample are naturally included in the training set with our method. Hence, the PE property of AMVB-GNN significantly contributes to diminishing both the training sample complexity and time.

}

\subsection{Generalize to Different Angular Resolutions and Numbers of Grids}\label{sec:general}
The multi-grid LSCM scenario requires flexibility in adjusting grid density and angular resolution for different tasks in offline network optimization. Unlike traditional approaches, our framework allows dynamic adaptation of grid and angle parameters, enhancing versatility and effectiveness. In the proposed AMVB-GNN, there are only three different kinds of learnable weights and bias $(W_{AA},b_{AA})$, $(W_{AB},b_{AB})$, and $(W_{BA},b_{BA})$ shared by each node, whose dimensions are irrelevant to the angular resolutions and the number of grids. Consequently, the proposed AMVB-GNN possesses the capability to accommodate a varying number of grids and angular resolutions using a single model. This feature allows us to train the AMVB-GNN with a specific dimension and subsequently apply it to diverse settings, enhancing its versatility and scalability across different tasks and scenarios. Moreover, the required number of training samples for AMVB-GNN is much smaller. The reason is training sample reusing since the learnable parameters are shared at each node.

\subsection{Unsupervised Online Training of AMVB-GNN}

{Given the input-output relationship of AMVB-GNN for the multi-grid LSCM, a novel unsupervised loss function can be obtained.} The output of AMVB-GNN is the estimation of $\left\{ {{\bm x}}_l \right\}_{l = 1}^{L}$, denoted by 
 $\left\{ {\hat{\bm x}}_l \right\}_{l = 1}^{L}=\text{AMVB-GNN}\left(\left\{ {{\bm y}}_l \right\}_{l = 1}^{L},{\bm \Psi};{\bm{\Theta}}\right)$ {where $\bm{\Theta}$ is  set of the learnable weights and bias, $\bm{\Theta}=\{W_{AA}^{(0)}, W_{AB}^{(0)}, W_{BA}^{(0)}, b_{AA}^{(0)}, b_{AB}^{(0)}, b_{BA}^{(0)} \cdots W_{AA}^{(K-1)}, W_{AB}^{(K-1)},$ $ W_{BA}^{(K-1)}, b_{AA}^{(K-1)}, b_{AB}^{(K-1)}, b_{BA}^{(K-1)}\}$.} Additionally,  using the beam-wise RSRP collected over time $T$,  we can reconstruct the expected RSRP from \eqref{obs} via $\left\{ {\hat{\bm y}}_l \right\}_{l = 1}^{L}{\approx}{\bm \Psi}\left\{ {\hat{\bm x}}_l \right\}_{l = 1}^{L}$. Therefore, we can learn $\bm{\Theta}$ by minimizing the following  unsupervised loss:
\begin{align}
\label{eq:loss}
    \text{LOSS}({\bm{\Theta}}):  = &\|\left\{ {{\bm y}}_l \right\}_{l = 1}^{L}-\bm \Psi\text{AMVB-GNN}\left(\left\{ {{\bm y}}_l \right\}_{l = 1}^{L},{\bm \Psi};{\bm{\Theta}}\right)\|^2_2\nonumber\\
      & +\tilde\lambda\|\text{AMVB-GNN}\left(\left\{ {{\bm y}}_l \right\}_{l = 1}^{L},{\bm \Psi};{\bm{\Theta}}\right)\|_1,
\end{align}
where $\|\cdot\|_1$ and $\|\cdot\|_2$ denote the $\ell_1$-Norm and $\ell_2$-Norm, respectively. The hyperparameter $\tilde\lambda$ is utilized to enforce sparsity in $\left\{ {\hat{\bm x}}_l \right\}_{l = 1}^{L}$ through the $\ell_1$-Norm. Training loss (\ref{eq:loss}) contains only one data point $\left\{\left\{ {{\bm y}}_l \right\}_{l = 1}^{L},{\bm \Psi}\right\}$ and eliminates the requirement of ground-truth APS. It also enables online adaptation of the proposed AMVB-GNN where the learnable weights and bias can be updated in an online manner with a streaming collection of RSRPs via the optimization of  (\ref{eq:loss}).
 \section{Simulation Results}\label{sec:6}
 {
This section presents experiments showcasing the effectiveness and efficiency of our proposed AMVB-GNN when compared to state-of-the-art (SOTA) prior baselines. All experiments were conducted using Python 3.8.19 with PyTorch 2.1.0 and DGL 2.1.0.cu118.
\subsection{List of Baseline Methods}
The baseline methods are listed as follows.
\subsubsection{Baseline 1 (MVB-GNN)} In this baseline, the calculations of $\bm{\mu}_l$ and $\tilde{\bm {\Sigma}}_l$ follow (\ref{eq: posterior22}) and (\ref{eq: posterior11}) by using Gaussian elimination to perform the matrix inverse to demonstrate the computational efficiency of the proposed method. 
\subsubsection{Baseline 2 (GroupLASSO)\cite{friedman2010note}}
This baseline method considers $[\bm{x}_1,\ldots,\bm{x}_L]$ as a row-sparse matrix, and solves the corresponding sparse recovery problem by coordinate descent to show the advantage of leveraging the Markovian structured sparsity in the proposed method.
 
\subsubsection{Baseline 3 (Markov-VBI)\cite{chen2017structured}} This baseline is a VBI-based algorithm considering a Markovian chain prior tailored to address the multi-grid LSCM task with fixed $\rho_{01}$ and $\rho_{10}$ to demonstrate the robustness of the proposed method to manual hyper-parameters\footnote{In the experiments of this paper, we set $\rho_{01}=0.2, \rho_{10}=0.8$ in the tradition Markov-VBI to obtain a better performance of this baseline.}.
\subsubsection{Baseline 4 (MLP-VBI)} In this baseline, we replace the Markov-GNN module in MVB-GNN with a simple $3$-layers multi-layer Perceptron (MLP) module. This aims to show the efficiency of the proposed GNN design.
{
\subsubsection{Baseline 5 (MAX-Norm)\cite{ning2022multi}} In this baseline, we adopt a max regularization term to enforce structured sparsity of APSs and use CVXPY solver \cite{diamond2016cvxpy} to optimize this non-differentiable but convex problem with penalties.
\subsubsection{Baseline 6 (TMSBL)\cite{zhang2011sparse}} In this baseline, TMSBL was originally designed to exploit temporal correlation to achieve smooth temporal dynamics. This method assumes a block structure where temporal correlations are modeled within the blocks. Automatic Relevance Determination (ARD) \cite{mackay1995probable} is used to identify active sources (blocks) and eliminate irrelevant ones. Then this different correlation model can also be used for multiple spatial grids to compare our proposed VBI-based model insighted by Markovian chain prior model.}
 \subsection{Setup of Training}\label{Setup}
 
 To acquire the requisite training data, we commence by configuring the parameters of the downlink system in Fig. \ref{fig:System Model} as follows: the number of antennas is set to $N_T=64$, the number of space angles is designated as $N=208$, while the number of beams is defined as $M=32$. Additionally, we establish the number of grids as $L=20$. Leveraging the UPA and Discrete Fourier Transform (DFT) codebook, we construct the measurement matrix $\bm \Psi \in \mathbb{R}^{32\times 208}$, essential for subsequent signal processing operations. {And the choice of these hyperparameters for the IVBI module are below: $\hat a=0.3, \hat b=0.3,\bar a=0.3,\bar b=0.0001$ and $a=b=6e^{-8}$.}

The ground-truth APS of $L=20$ grids is simulated in accordance with (\ref{eq:px}) and (\ref{markov prior}), incorporating parameters $\rho_{01}=0.001$ and $\rho_{10}=0.099$. Initially, a $3$-sparse vector is uniformly and randomly selected to represent the APS of the first grid. Subsequently, we proceed to generate each training data point $\left\{ {{\bm y}}_l \right\}_{l = 1}^{L}$ by $\bm y_l=\bm\Psi\bm x_l+\bm n_l $, incorporating Gaussian noise at a fixed Signal-to-Noise Ratio (SNR) of $10$ dB.

During the training phase, a total of $1000$ data points are meticulously collected through the aforementioned procedures, ensuring a robust dataset for subsequent algorithmic training and updating $\bm \Theta$ by minimizing the unsupervised loss (\ref{eq:loss}) in an online training scheme, which totally costs about two hours.

 \subsection{Generalization Study}
 To demonstrate the robust generalization capabilities of our proposed method, we systematically generate test data sets with varying parameters, including $N$, $L$, and different transition probabilities $\{\rho_{01},\rho_{10}\}$, while varying the Signal-to-Noise Ratio (SNR) from $-10$ dB to $30$ dB. To quantitatively assess the performance, we introduce the accuracy metric (ACC), defined as:

\[
\text{ACC}=\frac{1}{L}\sum_{l=1}^{L}\frac{C_l}{Z_l},
\]
{where $C_l$ denotes the number of correctly recovered non-zero entries of the estimation at the $l$-th grid, w.r.t the $l$-th vector in the output of the model, $Z_l$ denotes the total entries of angles for the $l$-th grid in the ground truth.}

\begin{figure}[ht!]
    \centering
    \includegraphics[width=0.53\textwidth]{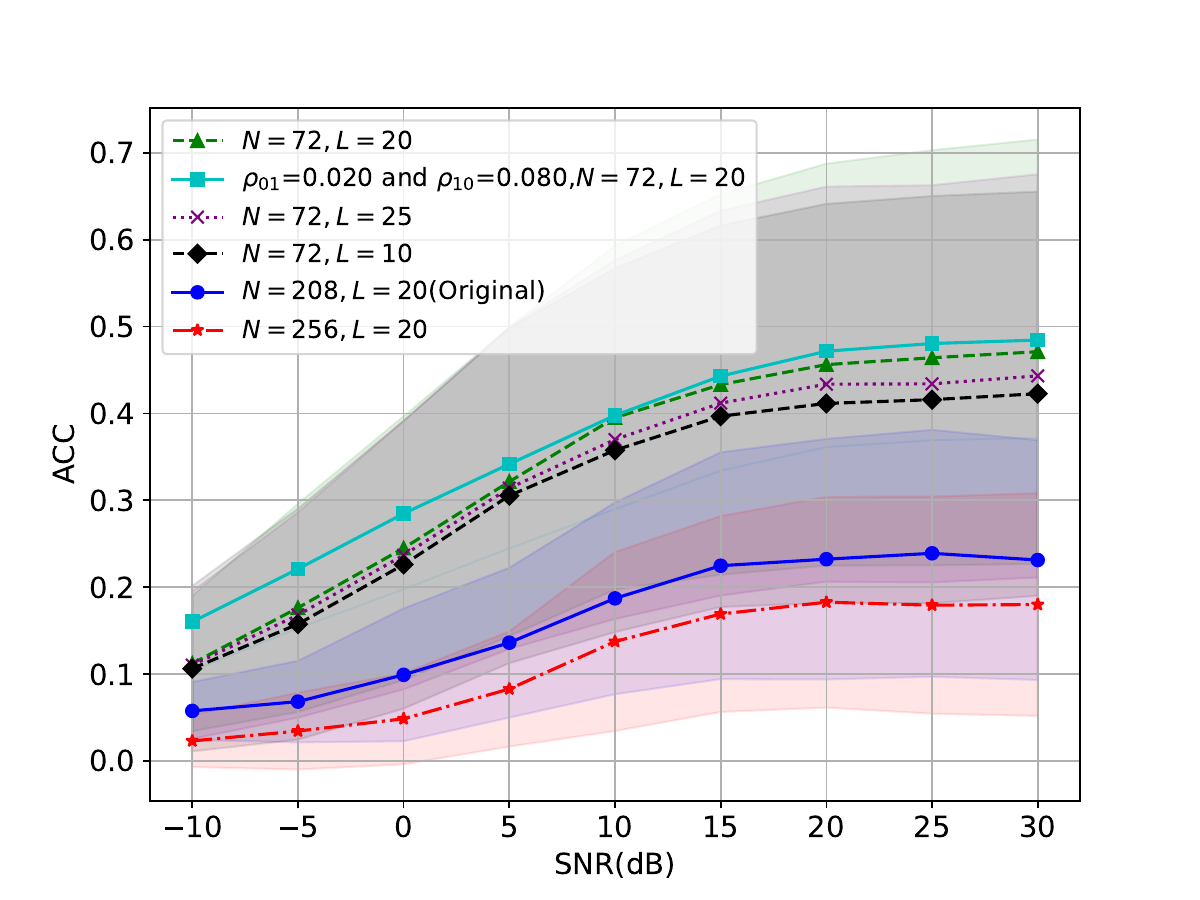}
    \caption{Comparison among six different settings by trained AMVB-GNN. The performance of the AMVB-GNN under the original settings, as outlined in Section \ref{Setup}, is depicted by the blue solid line. In contrast, the cyan solid line illustrates the outcomes achieved by specifically adjusting the parameters $\rho_{01}$ and $\rho_{10}$, leading to distinct data generation scenarios for the test dataset. Additionally, the remaining four lines on the graph represent variations in accuracy metrics resulting from adjustments in angular resolutions and the numbers of grids.}
    \label{general}
    
\end{figure}
The performance comparisons are depicted in Fig. \ref{general}. The findings suggest that trained AMVB-GNN demonstrates superior generalization across a wide spectrum of parameter variations. For instance, the performance of ``$N=208, L=20$ (Original)" exceeds an ACC of 20\% at SNR = 15 dB, while the performance of ``$N=256, L=20$" is approximately 16\%, and the ACC performance of ``$N=72, L=20$" even surpasses an ACC of 40\%. This indicates that the trained AMVB-GNN exhibits resilience to alterations in the number of grids ($L$) and the number of paths ($N$). Moreover, comparing the performance of ``$N=72, L=20$" to ``$\rho_{01}=0.020$ and $\rho_{10}=0.080, N=72, L=20$", they almost achieved equal results, such as over 40\% ACC at 15 dB SNR, highlighting the robustness of the model to fluctuations in transition probabilities ($\rho_{01}$ and $\rho_{10}$). All of this robustness is attributed to the innovative HeteMarkov-graph architecture, which effectively desensitizes the AMVB-GNN to hyper-parameters.

Furthermore, our investigation reveals an intriguing guideline that the AMVB-GNN, trained on a dataset characterized by relatively high angular resolution, e.g. $N\!=\!208$, exhibits enhanced performance when tested on datasets featuring lower angular resolutions, e.g. $N\!=\!72$. This noteworthy observation underscores the network's robustness and adaptability across varying resolution settings. In Section \ref{sec:general}, we have delved deeper into this phenomenon by analyzing distinct data generation scenarios for the training data and test data.

 \subsection{Performance and Efficiency Comparison}

 In our experiments, we also include several baseline algorithms for comparative analysis. To comprehensively evaluate performance, we utilize three distinct test datasets, each consisting of $200$ samples. {We also discuss the impact of different distributions between training and test data on the proposed GNN-based model and also introduce another metric mean square error (MSE), defined as:
\[
\text{MSE}=\frac{1}{L}\sum_{l=1}^{L}\|\bm y_l-\hat{\bm y}_l\|_2^2,
\]
 where $\bm y_l$ represents the the ground truth RSRP value and $\hat{\bm y}_l$ denotes the the recovered RSRP value by $\hat{\bm y}_l=\bm \Psi\hat{\bm x}_l$ for the $l$-th grid.} Firstly, in the Simulated dataset, testing data is generated following the same procedure as outlined in Section \ref{Setup}. Secondly, in the i.i.d Gaussian dataset, testing data is generated by replacing ${\bm \Psi} \in \mathbb{R}^{M\times N}$ in Section~\ref{Setup} with a matrix of the same dimension following an i.i.d Gaussian distribution. Lastly, in the DeepMIMO datasets, we generate RSRP on different grids based on the DeepMIMO dataset \cite{alkhateeb2019deepmimo}. This dataset, derived from extensive real-world measurements, presents an intricate array of environmental factors and propagation conditions. 
 \begin{figure*}[ht]
\centering
  \begin{subfigure}{0.3\textwidth}
   \centering
    \includegraphics[width=\textwidth]{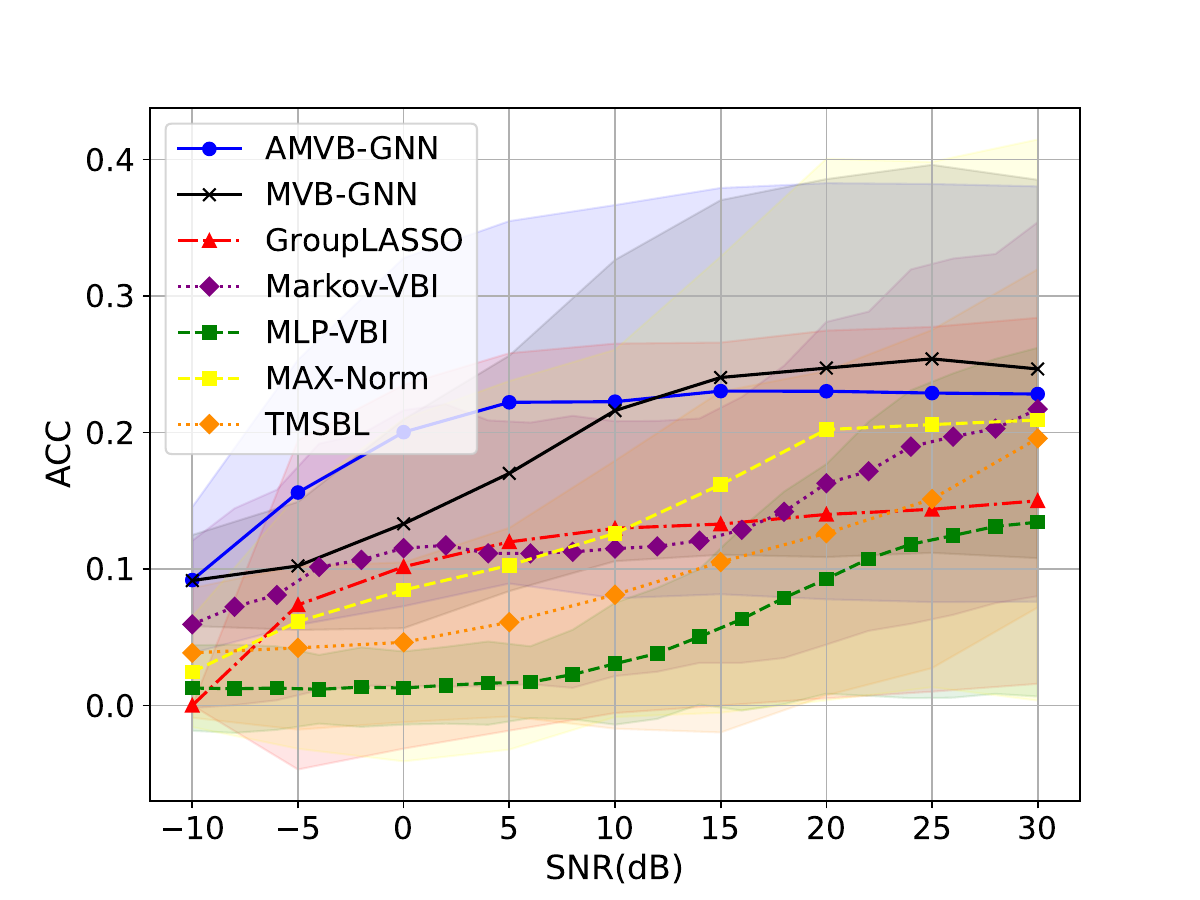}
    \caption{Simulated Dataset}
    \label{fig:Simulated_Data}
\end{subfigure}
\begin{subfigure}{0.3\textwidth}
\centering
    \includegraphics[width=\textwidth]{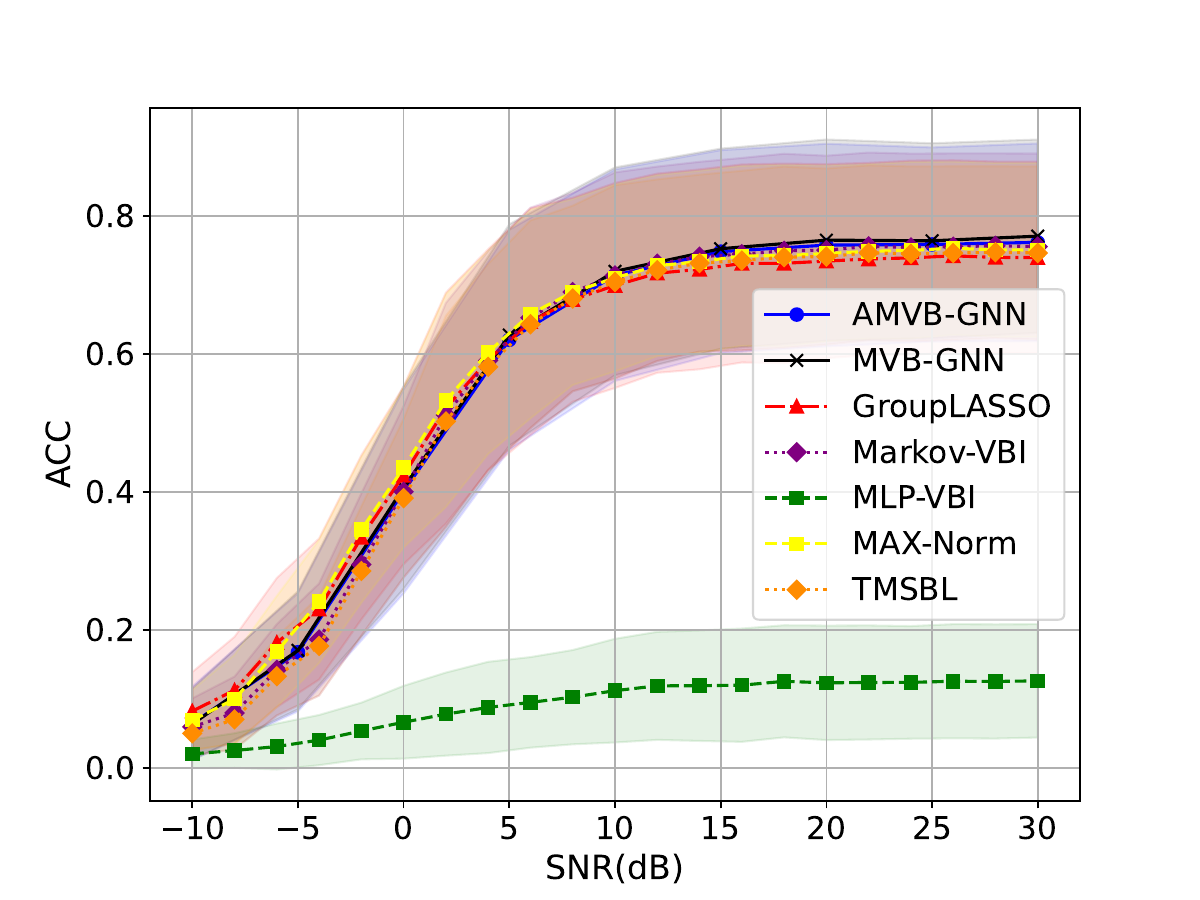}
    \caption{I.I.D Gaussian Dataset }
    \label{fig:IID_Data}
\end{subfigure} 
\begin{subfigure}{0.3\textwidth}
\centering
    \includegraphics[width=\textwidth]{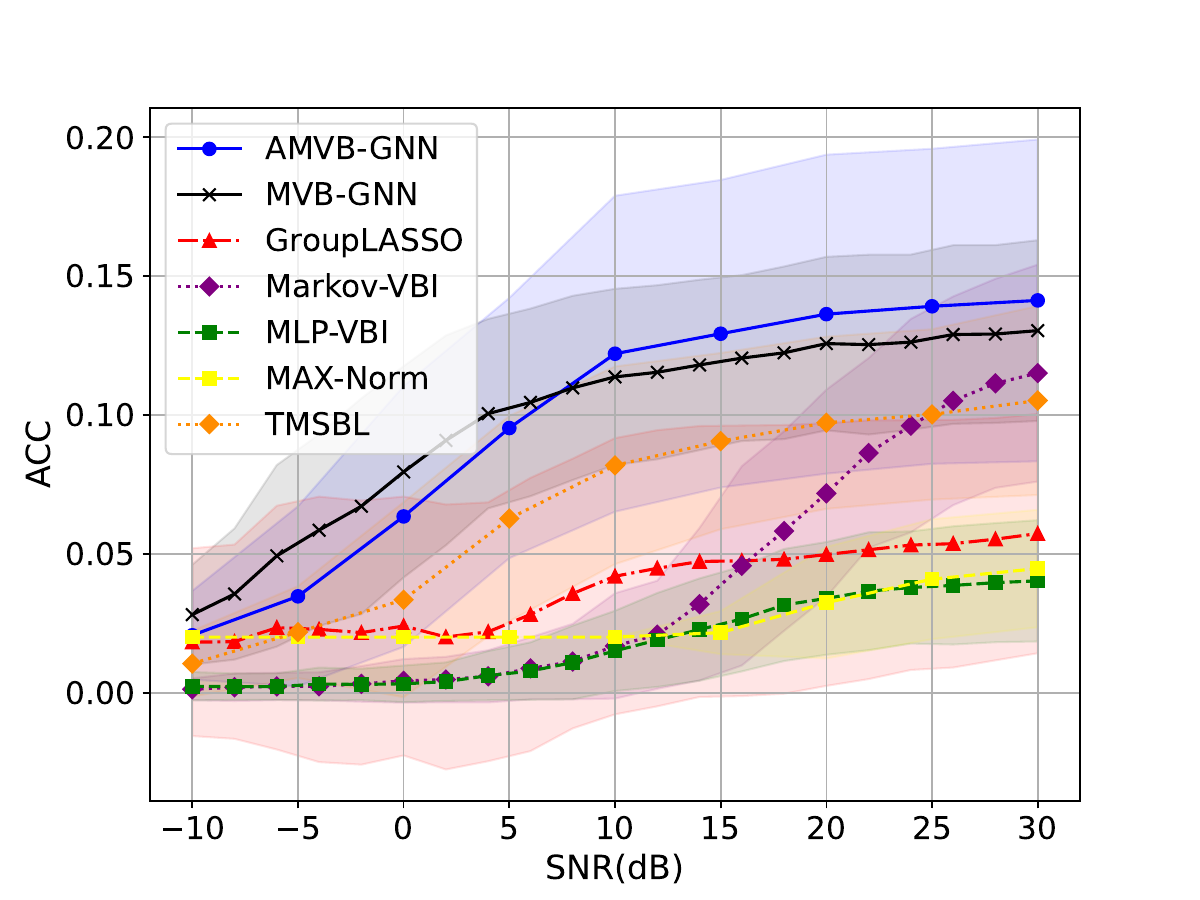}
    \caption{DeepMIMO Dataset}
    \label{fig:DeepMIMO_Data}
\end{subfigure} 
  \begin{subfigure}{0.3\textwidth}
   \centering
    \includegraphics[width=\textwidth]{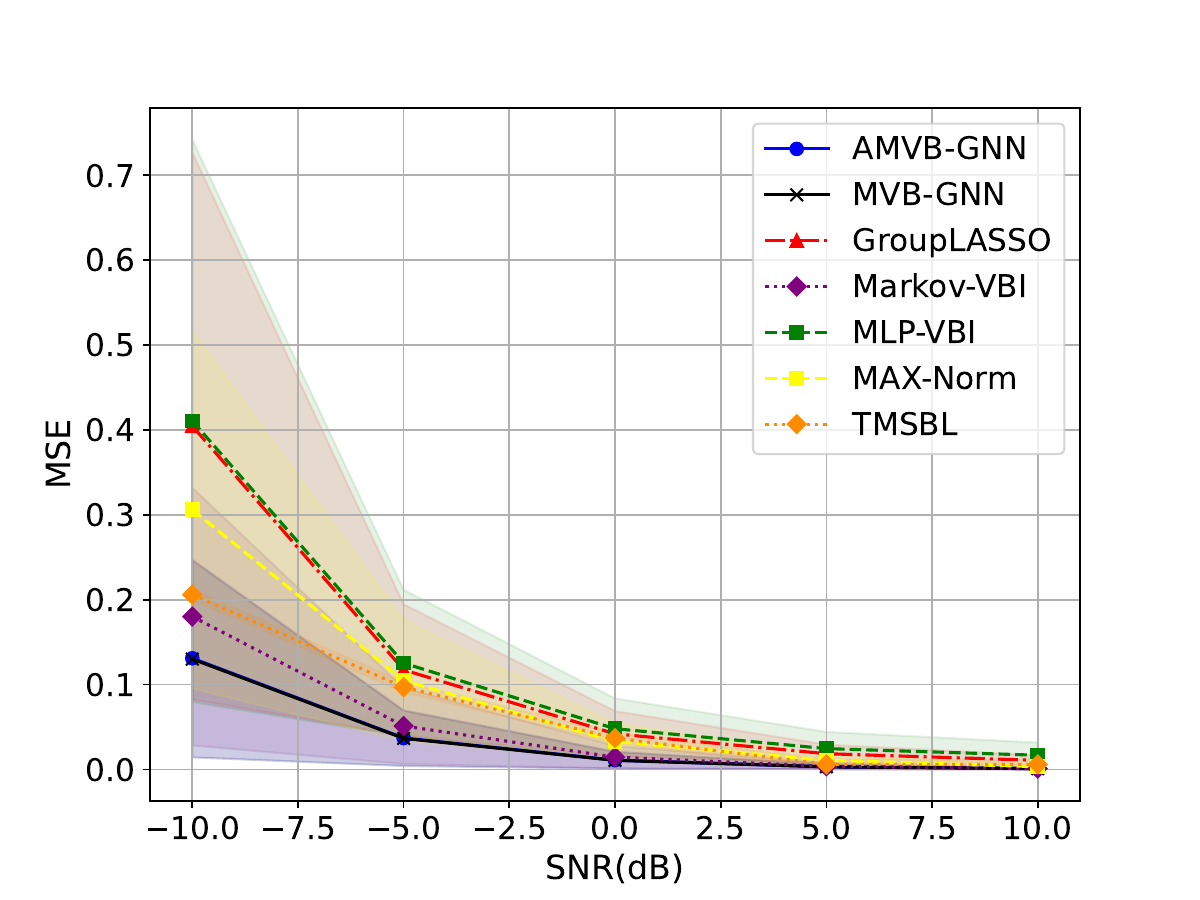}
    \caption{Simulated Dataset}
    \label{fig:Simulated_MSE}
\end{subfigure}
\begin{subfigure}{0.3\textwidth}
\centering
    \includegraphics[width=\textwidth]{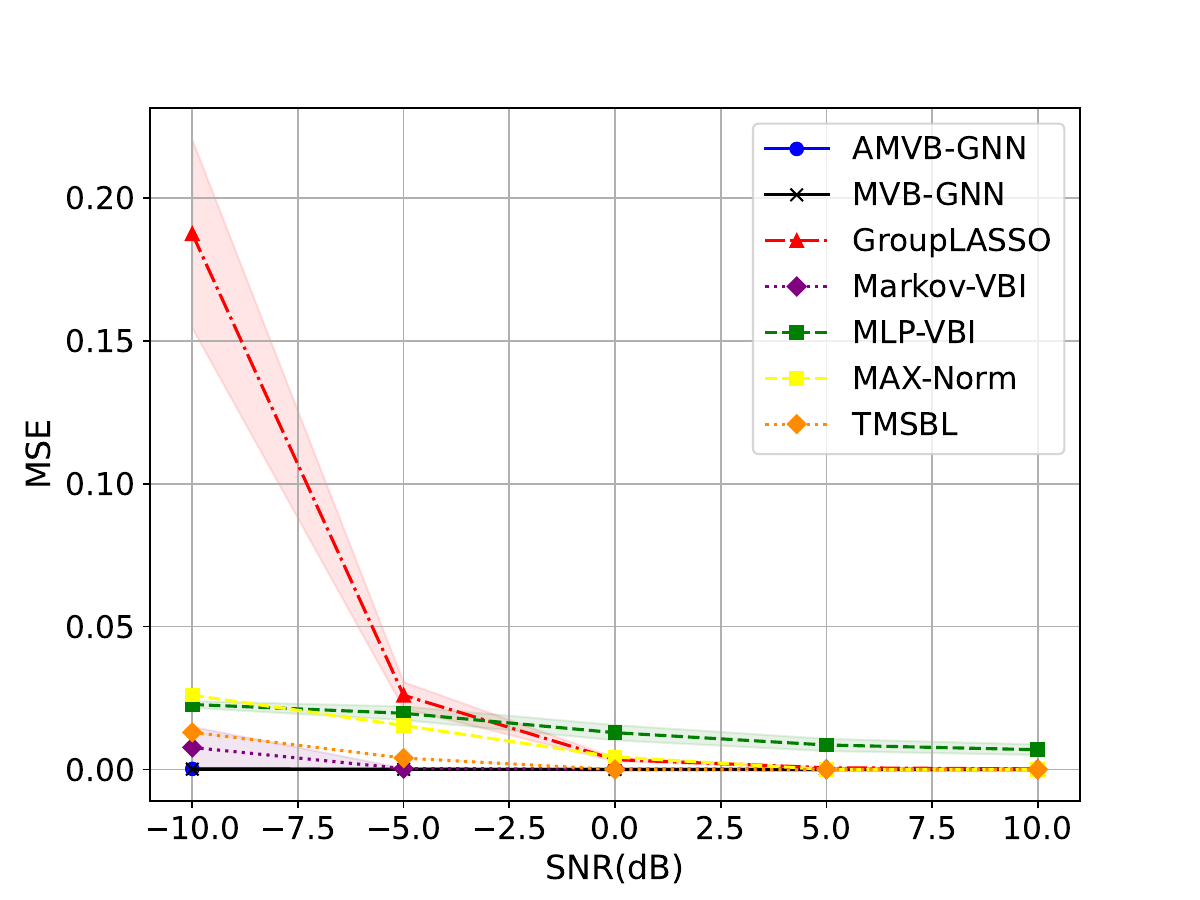}
    \caption{I.I.D Gaussian Dataset }
    \label{fig:IID_MSE}
\end{subfigure} 
\begin{subfigure}{0.3\textwidth}
\centering
    \includegraphics[width=\textwidth]{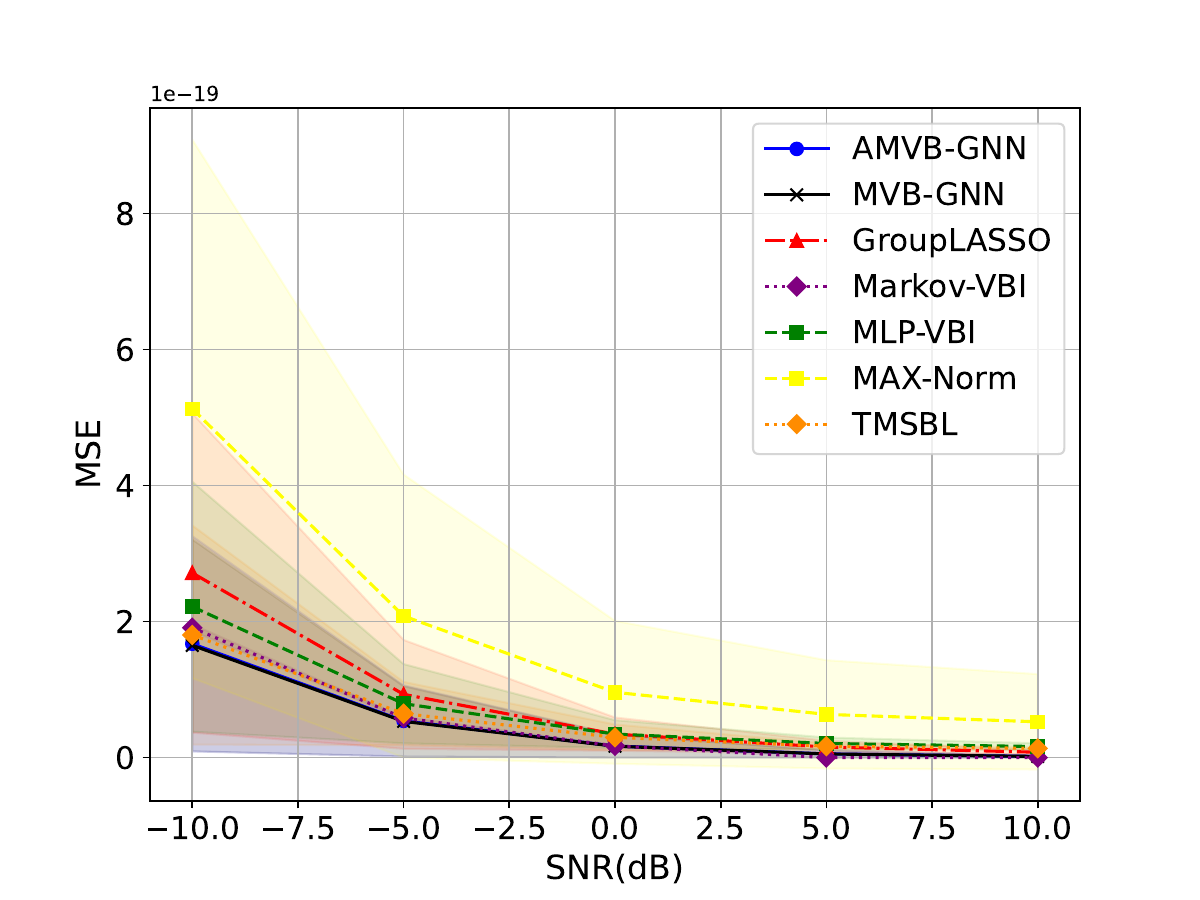}
    \caption{DeepMIMO Dataset}
    \label{fig:DeepMIMO_MSE}
\end{subfigure} 
  \caption{Performance Comparisons on metric ACC and MSE among AMVB-GNN, MVB-GNN, GroupLASSO, Markov-VBI, MLP-VBI, MAX-Norm and TMSBL on three distinct test datasets. The band interval surrounding the curves of different algorithms represents their respective confidence intervals at the corresponding SNR.}\label{fig:Comparision}
\end{figure*}
\begin{table*}
    \centering
    \caption{Exucting Time Comparison}
    \begin{tabular}{|cccccccc|}
\toprule
    \hline
         Method:&AMVB-GNN&MVB-GNN&Markov-VBI&MLP-VBI&GroupLASSO&MAX-Norm&TMSBL\\
         \hline
Time(ms):&5277.7743&123709.5375&1612944.3033&146227.9091&45310.0119&32806.8850&46598.7870\\
        \hline
         \bottomrule
    \end{tabular}
    \label{tab:time}
\end{table*}}

{The comparison of ACC results across these datasets is presented in the first line of Fig. \ref{fig:Comparision} while the MSE results are compared in the second line of Fig. \ref{fig:Comparision}}. {Note that the AMVB-GNN and MVB-GNN is just trained on the Simulated dataset following the setup in Section \ref{Setup}.} The first test dataset replicates the conditions encountered during training, providing a benchmark for evaluating algorithmic performance under similar conditions. Here, the AMVB-GNN consistently outperforms the prior baseline algorithms while achieving a similar performance as MVB-GNN. Specially, if we target an SNR = 15 dB, then both the AMVB-GNN and MVB-GNN models exhibit a marginal performance enhancement of approximately 10\% compared with the other baselines. In contrast, the i.i.d Gaussian dataset presents a departure from the structured nature of the Simulated dataset, offering a more ideal environment for algorithmic inference. Despite this, AMVB-GNN demonstrates remarkable resilience, achieving ideal performance levels comparable to MVB-GNN and the other baselines, with the exception of MLP-VBI. Notably, it nearly reaches the ACC of 80\% after an SNR of 10 dB, highlighting the adaptability of the proposed graph-based model to diverse data distributions. Moreover, the DeepMIMO dataset introduces a challenging real-world framework. Here, AMVB-GNN and MVB-GNN consistently exhibit more robust performance compared to other baselines across a wide range of SNR from -10 dB to 30 dB. Moreover, they demonstrate a more rapidly increasing trend in performance as SNR increases, indicating their superior adaptability to varying levels of noise in the data within practical wireless communication scenarios.  {Similar to the comparison of ACC results, following the comparison of MSE results, the AMVB-GNN achieves performance comparable to that of the MVB-GNN and outperforms other baseline models within three distinct datasets with lower MSE. This indicates that AMVB-GNN not only maintains a high level of accuracy but also provides superior performance in terms of minimizing error, demonstrating its robustness and effectiveness across different evaluation metrics, which also verifies the proposed model's robustness and generalization in out-of-distribution and further validates its potential for real-world deployment across a diverse range of scenarios and applications.}

Furthermore, to assess computational efficiency, we compare the GPU processing times\footnote{All instances of 'Time(ms)' in this table represent the mean duration it takes for one of the algorithms to perform one complete inference cycle on one data point of a given simulated test dataset on SNR of 30 dB, conducted on an NVIDIA GTX 4090.}, depicted in TABLE~\ref{tab:time}. For fair comparison, we use Gaussian elimination to perform the inverse operation in all baselines. Through meticulous analysis of GPU processing times, we observe that AMVB-GNN offers superior computational efficiency compared to other baselines. {This improvement is attributed to the elimination of the inversion process of ill-conditioned and large-scale matrices within the \textbf{Update} $\bm x$ by diagonalization and robust GH stochastic trace estimator within \textbf{Update} $\bm \beta$ by CGD method.} This underscores the algorithm's suitability for real-time applications where computational resources are constrained.

{
\subsection{Online Training Ability}
In this experiment, we focus on evaluating the online training ability of the proposed unsupervised loss function of AMVB-GNN when dealing with sequential data points. Specifically, we adhere to the setup outlined in Section \ref{Setup} to generate 10,000 data points. We leverage these data points to train our proposed AMVB-GNN by applying the adaptive moment estimation (Adam) algorithm with the objective of updating the learnable weights and biases $\bm{\Theta}$ after receiving each sequential data point $\left\{\left\{ {{\bm y}}_l \right\}_{l = 1}^{L},{\bm \Psi}\right\}$ on each iteration, which we call \textit{one-step-per-sample online training}. Consequently, in this case, when we receive $\left\{\left\{ {{\bm y}}_l \right\}_{l = 1}^{L},{\bm \Psi}\right\}$ at a specific time slot, the online training procedure executes a single step of the Adam iteration to update the weights $\bm{\Theta}$ accordingly. Subsequently, the model undergoes one inference step for $\left\{\left\{ {{\bm y}}_l \right\}_{l = 1}^{L},{\bm \Psi}\right\}$  based on the current updated weights. Thus, it can keep track of the changing channel environment on the fly by continuously adjusting its weights based on the received data point in each time slot. This adaptive capability ensures that the AMVB-GNN remains responsive to changes in the environment, thereby facilitating robust and efficient performance in dynamic scenarios.

\begin{figure}[ht!]
    \centering
    \includegraphics[width=0.53\textwidth]{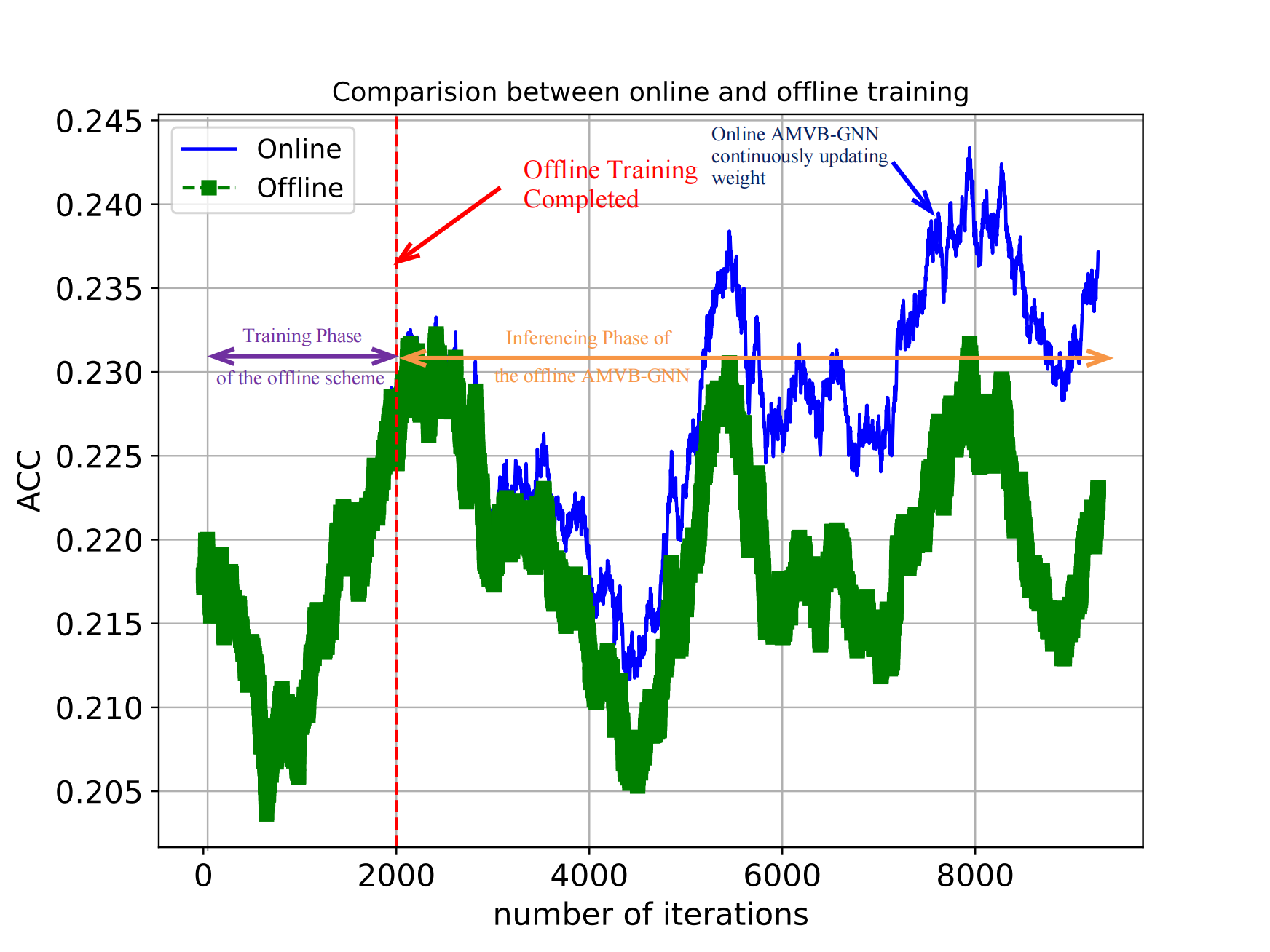}
    \caption{Channel tracking ability of the online AMVB-GNN at SNR=10 dB. The offline weights are fixed after completion of
the training phase at the 2000-th iteration, but the online one is continuously updating the weight.}
    \label{online_loss}
\end{figure}
Fig. \ref{online_loss} illustrates the sample path of the ACC versus iteration number for both online training and offline training schemes. In the offline training scenario, the model is trained for the first 2000 iterations, after which the weights are frozen and applied to new data points. As depicted in Fig. \ref{online_loss}, the ACC of the offline model stabilizes over time, as the weights remain fixed. Conversely, the online model demonstrates better performance and the ability to track changing data on the fly by continuously adjusting the AMVB-GNN weights based on the received data points. This simulation verifies that our proposed unsupervised loss function is able to achieve online training of the proposed model.}

\section{Discussion And Future Plan}\label{sec:7}
{
This paper has introduced a graph-based approach AMVB-GNN for multi-grid LSCM, combining a heterogeneous Markovian graph model with the VBI-based model to optimize offline network performance. The model has achieved structured sparsity, supports unsupervised online learning, and demonstrates scalability in real-world applicability. The framework have outperformed baselines in efficiency by replacing the traditional VBI's matrix inversion bottleneck with diagonalization and the robust Girard–Hutchinson stochastic trace estimation with CGD method, reducing iteration times through a deep unfolding scheme. The AMVB-GNN’s partial permutation equivalence further has enhanced learning efficiency and robustness. {However, challenges remain, particularly when several beams of received RSRP are missing or the measurement matrix becomes flatter, making optimization more difficult due to the ill-conditioned matrix and learning more challenging due to fewer training samples. Future work will focus on addressing these issues by developing methods to fill in missing RSRP beams. Meanwhile, we acknowledge that, in practice, even the long-term statistics can evolve when the interval time becomes sufficiently long. Addressing this dynamic aspect is an important future research direction, and we will pursue this in subsequent work.}

 \appendices
 \section{Proof of Proposition \ref{thm:prop1}}\label{app:proofprop1}
 {Given the proposed HeteMarkov-Graph, there are two types of vertices $\mathcal{V}_A$ and $\mathcal{V}_B$.  In the  Markov-GNN of the $j$-th hyper layer, we denote the input feature of $i$-th vertex    on $\mathcal{V}_A$ as $\bm{\omega}_A^{(0)}[i]= \bm{\Omega}_A^{j}[i]=\bm{\Omega}^{j}[LN+i]=\tilde\zeta_{n,l}^{j}$ for $i=1,\ldots, LN$,
   and the input feature of $i$-th vertex in $\mathcal{V}_B$ as $\bm{\omega}_B^{(0)}[i]=\bm{\Omega}_B^{j}[i]=\bm{\Omega}^{j}[i]=\zeta_{n,l}^{j}$  for $i=1,\ldots, LN$, and the output of feature of $i$-th vertex in  $\mathcal{V}_A$ and  $\mathcal{V}_B$ after  $k$ layers in Markov-GNN as $\bm{\omega}_A^{(k)}[i]$ and $\bm{\omega}_B^{(k)}[i]$, respectively. As specified in  Algorithm \ref{alg:Markov-GNN}, we have $i=(l-1)N+n$. The permuted graph according to permutation matrix $\bm \Pi$  can be seen as an index-wise permutation operation on the input features on vertices. To prove  Proposition \ref{thm:prop1}, we show the permutation equivariance among index $l$ in $\mathcal{V}_A$ and $\mathcal{V}_B$ under the same $q$, as follows. 
 We first introduce the following definition of the partial permutation operator $\bm\pi$.
       \begin{defn}[Partial permutation operator $\bm\pi$ ]\label{def:Anpi}
           $\bm\pi$ is the permutation operator corresponding to $\bm\Pi^x$ that permutes the vertices in both $\mathcal V_A$ and $\mathcal V_B$ among the $l$ indices, so that
           \begin{equation}
           \begin{aligned}
               &\bm\pi((l-1)N+n)=(q(l)-1)N+n,\\
               &(\bm\Pi^x\bm x)[\bm\pi(i)]=\bm x[i],
           \end{aligned}
       \end{equation}
       for $l\in[L]$, $n\in[N]$, and $\bm x\in\mathbb R^{LN}$.
       \end{defn}
       \begin{defn}[Feature of vertex $\hat {\bm{\omega}}_A^{(k)}, \hat {\bm{\omega}}_B^{(k)}$ in permutated graph caused by partial permutation operator $\bm\pi$]
           After applying the partial permutation operator $\bm\pi$, $\hat {\bm{\omega}}_A^{(k)}$ is the feature of vertex on $\mathcal{V}_A$ in the $k$-the layers while $\hat {\bm{\omega}}_B^{(k)}$ is the feature of vertex on $\mathcal{V}_B$ in the $k$-th layers in the permuted graph.
       \end{defn}
        Let the input feature of $i$-th vertex on $\mathcal{V}_A$ in the {\em permuted graph} be $\hat{\bm{\omega}}_A^{(0)}[i]$ which satisfies
        \begin{equation}
            \hat{\bm{\omega}}_A^{(0)}[i]=(\bm{\Pi} \bm{\Omega}^{j})[LN+i].
        \end{equation}
        For the corresponding type-$B$ input in the permuted graph, we have
        \begin{equation}
            \hat{\bm{\omega}}_B^{(0)}[i]=(\bm\Pi\bm{\Omega}^{j})[i].
        \end{equation}
          Let $\hat{\mathcal N}$ and $\hat c$ denote the neighbor sets and degree factors computed from $\bm\Pi\bm A\bm\Pi^\top$. Due to  Definition \ref{def:Anpi} of the partial permutation operator, we have
   \begin{align}
   &  i=(l-1)N+n,\\
   & \hat {\bm{\omega}}_A^{(0)}[\bm\pi(i)]=\bm{\omega}_A^{(0)}[i]=\tilde\zeta_{n,l}^{j}, \label{eq:An1}\\
    & \hat {\bm{\omega}}_B^{(0)}[\bm\pi(i)]=\bm{\omega}_B^{(0)}[i]=\zeta_{n,l}^{j}, \label{eq:An11}\\
    &\hat{\mathcal N}_{AA}(\bm\pi(i))=\{\bm\pi(i^\prime)\mid i^\prime\in\mathcal N_{AA}(i)\},\label{eq:An2}\\
    &\hat{\mathcal N}_{AB}(\bm\pi(i))=\{\bm\pi(i^\prime)\mid i^\prime\in\mathcal N_{AB}(i)\},\label{eq:An3}\\
    &\hat{\mathcal N}_{BA}(\bm\pi(i))=\{\bm\pi(i^\prime)\mid i^\prime\in\mathcal N_{BA}(i)\},\label{eq:An22}\\
    &\hat c^{AA}_{\bm\pi(i),\bm\pi(i^\prime)}=\sqrt{|\mathcal N_{AA}(i)|\,|\mathcal N_{AA}(i^\prime)|}=c^{AA}_{ii^\prime},\label{eq:An4}\\
    &\hat c^{AB}_{\bm\pi(i),\bm\pi(i^\prime)}=\sqrt{|\mathcal N_{AB}(i)|\,|\mathcal N_{BA}(i^\prime)|}=c^{AB}_{ii^\prime},\label{eq:An5}\\
    &\hat c^{BA}_{\bm\pi(i),\bm\pi(i^\prime)}=\sqrt{|\mathcal N_{BA}(i)|\,|\mathcal N_{AB}(i^\prime)|}=c^{BA}_{ii^\prime}.\label{eq:An55}
\end{align}
For a fixed $q$, we prove $\hat {\bm{\omega}}_A^{(k)}[\bm\pi(i)]=\bm{\omega}_A^{(k)}[i], \hat {\bm{\omega}}_B^{(k)}[\bm\pi(i)]=\bm{\omega}_B^{(k)}[i], \forall i \in [LN]$ by induction:
1) The base case of $k=0$ follows by (\ref{eq:An1}) and (\ref{eq:An11}).
2) Assume $\hat {\bm{\omega}}_A^{(k-1)}[\bm\pi(i)]=\bm{\omega}_A^{(k-1)}[i], \hat {\bm{\omega}}_B^{(k-1)}[\bm\pi(i)]=\bm{\omega}_B^{(k-1)}[i], \forall i \in [LN]$. Then, following lines 7-11 in Algorithm \ref{alg:Markov-GNN} we have
\begin{equation}
    \begin{aligned}
\bm{\omega}^{(k)}_A[i]=&\bm{\sigma}\left(b^{(k-1)}_{AA}+\sum_{i^{\prime}\in \mathcal{N}_{AA}(i)}\frac{1}{c^{AA}_{ii^{\prime}}}\bm{{\omega}}_A^{(k-1)}[i^{\prime}]W_{AA}^{(k-1)}\right)\\ &+\bm{\sigma}\left(b^{(k-1)}_{AB}+\sum_{i^{\prime}\in \mathcal{N}_{AB}(i)}\frac{1}{c^{AB}_{ii^{\prime}}}\bm{{\omega}}_B^{(k-1)}[i^{\prime}]W_{AB}^{(k-1)}\right) \label{eq:Aneq0}
 \end{aligned}
\end{equation}
\begin{equation}
    \begin{aligned}
\bm{\omega}^{(k)}_B[i]=&\bm{\sigma}\left(b^{(k-1)}_{BA}+\sum_{i^{\prime}\in \mathcal{N}_{BA}(i)}\frac{1}{c^{BA}_{ii^{\prime}}}\bm{{\omega}}_A^{(k-1)}[i^{\prime}]W_{BA}^{(k-1)}\right)\label{eq:Aneq1}
 \end{aligned}
\end{equation}
\begin{equation*}
    \begin{aligned}
    &\hat {\bm{\omega}}^{(k)}_A[\bm\pi(i)]=\\&\bm{\sigma}\left(b^{(k-1)}_{AA}+\sum_{i^{\prime}\in \hat{\mathcal N}_{AA}(\bm\pi(i))}\frac{1}{\hat c^{AA}_{\bm\pi(i)i^{\prime}}}\hat {\bm{\omega}}_A^{(k-1)}[i^{\prime}]W_{AA}^{(k-1)}\right)\\ 
    &+\bm{\sigma}\left(b^{(k-1)}_{AB}+\sum_{i^{\prime}\in \hat{\mathcal N}_{AB}(\bm\pi(i))}\frac{1}{\hat c^{AB}_{\bm\pi(i)i^{\prime}}}\hat{\bm{{\omega}}}_B^{(k-1)}[i^{\prime}]W_{AB}^{(k-1)}\right)\\
     \end{aligned}
\end{equation*}
\begin{equation*}
    \begin{aligned}
  {=}&\bm{\sigma}\left(b^{(k-1)}_{AA}+\sum_{ i^{\prime}\in\mathcal{N}_{AA}(i)}\frac{1}{c^{AA}_{i i^{\prime}}} {\bm{\omega}}_A^{(k-1)}[i^{\prime}]W_{AA}^{(k-1)}\right)\\ 
    &+\bm{\sigma}\left(b^{(k-1)}_{AB}+\sum_{i^{\prime}\in \mathcal{N}_{AB}(i)}\frac{1}{c^{AB}_{ii^{\prime}}}\bm{{\omega}}_B^{(k-1)}[i^{\prime}]W_{AB}^{(k-1)}\right)
  \end{aligned}
\end{equation*}
\begin{equation}
    \begin{aligned}
        &\hat {\bm{\omega}}^{(k)}_B[\bm\pi(i)]=\\
    &\bm{\sigma}\left(b^{(k-1)}_{BA}+\sum_{i^{\prime}\in \hat{\mathcal{N}}_{BA}(\bm\pi(i))}\frac{1}{\hat c^{BA}_{\bm\pi(i)i^{\prime}}}{\hat{\bm \omega}_A}^{(k-1)}[i^{\prime}]W_{BA}^{(k-1)}\right)\\
  &
  {=}\bm{\sigma}\left(b^{(k-1)}_{BA}+\sum_{i^{\prime}\in \mathcal{N}_{BA}(i)}\frac{1}{c^{BA}_{ii^{\prime}}}\bm{{\omega}}_A^{(k-1)}[i^{\prime}]W_{BA}^{(k-1)}\right)\label{eq:Aneq11}
    \end{aligned}
\end{equation}
Reindexing the neighbor sums and using the induction hypothesis gives the right-hand sides of \eqref{eq:Aneq0} and \eqref{eq:Aneq1}, respectively. Hence we have $\hat {\bm{\omega}}^{(k)}_A[\bm\pi(i)]= \bm{\omega}^{(k)}_A[i]$ and $\hat {\bm{\omega}}^{(k)}_B[\bm\pi(i)]= \bm{\omega}^{(k)}_B[i]$. Thus, for the $K$-layer Markov-GNN in the $j$-th hyper layer of AMVB-GNN, we have
\begin{equation}
\begin{aligned}
\hat {\bm{\omega}}^{(K)}_A[\bm\pi(i)]&=\bm{\omega}^{(K)}_A[i],\\
\hat {\bm{\omega}}^{(K)}_A[i]&=\Phi_1 (\bm{\Pi}   \bm{\Omega}^{j}, \bm{\Pi}  \bm{A}\bm{\Pi} ^\textnormal{T})[LN+i],\\
     \bm{\omega}^{(K)}_A[i]&= \bm{\Omega}^{j+1/2}[LN+i]\\
     \hat {\bm{\omega}}^{(K)}_B[\bm\pi(i)]&=\bm{\omega}^{(K)}_B[i],\\
\hat {\bm{\omega}}^{(K)}_B[i]&=\Phi_1 (\bm{\Pi}   \bm{\Omega}^{j}, \bm{\Pi}  \bm{A}\bm{\Pi} ^\textnormal{T})[i],\\
     \bm{\omega}^{(K)}_B[i]&= \bm{\Omega}^{j+1/2}[i].
\end{aligned}
\end{equation}
Combining with  Definition \ref{def:Anpi}, we have $\bm{\Pi}^\textnormal{T}\Phi_1 (\bm{\Pi}   \bm{\Omega}^{j}, \bm{\Pi}  \bm{A}\bm{\Pi} ^\textnormal{T})=\bm{\Omega}^{j+1/2}$.
  

 \section{Proof of Theorem \ref{thm:thm1}}\label{app:proofthm1}


\begin{defn}[The mapping of  IVBI module] We denote mapping of the IVBI module in the $j$-th hyper-layer as $\Phi_2:\left(\bm{r},\bm \Psi,\bm \lambda^{j},\bm \beta^{j},\bm{\Omega}^{j+1/2},{\bm\xi}\right)\mapsto \left(\bm \mu^{j+1},\bm \lambda^{j+1},\bm \beta^{j+1},\bm{\Omega}^{j+1}\right)$, where the inputs are $\bm \lambda^{j}=[(\left \langle{\bm\lambda}_{1}\right\rangle^{j})^\textnormal{T},\ldots,(\left \langle{\bm\lambda}_{L}\right\rangle^{j})^\textnormal{T}]^\textnormal{T}$ and $\bm\beta^{j}=[\langle\beta_1\rangle^{j},\ldots,\langle\beta_L\rangle^{j}]^\top$ and the outputs are $\bm \mu^{j+1}=[({\bm\mu}_{1}^{j+1})^\textnormal{T},\ldots,({\bm\mu}_{L}^{j+1})^\textnormal{T}]^\textnormal{T}$, $\bm \lambda^{j+1}=[(\left \langle{\bm\lambda}_{1}\right\rangle^{j+1})^\textnormal{T},\ldots,(\left \langle{\bm\lambda}_{L}\right\rangle^{j+1})^\textnormal{T}]^\textnormal{T}$ and  $\bm\beta^{j+1}=[\langle\beta_1\rangle^{j+1},\ldots,\langle\beta_L\rangle^{j+1}]^\top$ with ${\bm\mu}^{j+1}_{l}=[{\mu}^{j+1}_{1,l},\ldots,{\mu}^{j+1}_{n,l},\ldots,{\mu}^{j+1}_{N,l}]^{T}$, ${\left \langle\bm\lambda_{l}\right\rangle}^{j}=[{\left \langle\lambda_{1,l}\right\rangle}^{j},\ldots,{\left \langle\lambda_{n,l}\right\rangle}^{j},\ldots,{\left \langle\lambda_{N,l}\right\rangle}^{j}]^{T}$ and $\langle\beta_l\rangle^j$ is the scalar noise precision at grid $l$.

\end{defn}

\begin{defn}[Permutation operator $\bm \pi_l^{r}$ ]\label{def:pir}
           Given the partial permutation operator $\bm\pi$, $\bm \pi_l^{r}$ is a corresponding permutation operator corresponding to the subset of permutation matrix $\bm{\Pi}^r$ that  permutes the input $\bm r$ in a sense that 
           \begin{equation}
           \begin{aligned}
               &\bm \pi_l^{r}:[L]\to[L],\qquad \bm\pi_l^r(l)=q(l),\\
               &(\bm\Pi^r\bm r)[\bm\pi_l^r(l)]=  \bm{r}[l],
           \end{aligned}
       \end{equation}
       where $\bm r[l]=\bm y_l$ denotes the $l$-th block of $M$ measurements.
       \end{defn}
\begin{defn}[The novel mapping of  Markov-GNN Module with different inputs and outputs]
Combining $\Phi_1$ defined in Proposition 1, we can denote new mapping of the Markov-GNN Module in the $j$-th hyper-layer as $ {\hat{\Phi}_1}:{\hat{\Phi}_1}(\bm \mu^{j},\bm \lambda^{j},\bm \beta^{j},\bm{\Omega}^{j},\bm{A})= (\bm \lambda^{j},\bm \beta^{j},\bm{\Omega}^{j+1/2})$ such that $\left\{
    \begin{array}{c}
         \bm \lambda^{j}=\mathbf I_{LN}\bm \lambda^{j}  \\
         \bm \beta^{j} = \mathbf I_{L}\bm \beta^{j} \\
         \bm{\Omega}^{j+1/2}= \Phi_1(\bm{\Omega}^{j},\bm{A})
    \end{array}\right.$
where $\bm{A}$ is the adjacency matrix of HeteMarkov-Graph defined in (\ref{eqadj}) and $\mathbf I_d$ is the $d\times d$ identity matrix.
\end{defn}
Therefore the mapping of the $j$-th hyper layer in Algorithm \ref{alg:MVB-GNN} can be denoted as: 
\begin{align*}
    &\left(\bm \mu^{j+1},\bm \lambda^{j+1},\bm\beta^{j+1},\bm{\Omega}^{j+1}\right)\!\\
    =&\Phi_2\left(\bm r,\bm \Psi,{\hat{\Phi}_1}\!\left(\bm \mu^{j},\bm \lambda^{j},\bm \beta^{j},\bm{\Omega}^{j},\bm{A}\right), {\bm\xi}\right)
\end{align*}
Let $\bm\Pi_s=\operatorname{diag}(\bm\Pi^x,\bm\Pi^x,\bm Q,\bm\Pi)$ act on the four output blocks in their stated order. Fix the probes in $\bm\xi$ and assume the states agree at corresponding grids at the start of hyperlayer $j$. Then, we can first prove
\begin{align}
&\bm\Pi_s^\textnormal{T}\Phi_2\Bigl(\bm\Pi^r\bm r,\bm\Psi,\nonumber\\
&\quad\hat\Phi_1\bigl(\bm\Pi^x\bm\mu^j,\bm\Pi^x\bm\lambda^j,\bm Q\bm\beta^j,\bm\Pi\bm\Omega^j,\bm\Pi\bm A\bm\Pi^\top\bigr),\bm\xi\Bigr)\nonumber\\
   &=\left(\bm \mu^{j+1},\bm \lambda^{j+1},\bm \beta^{j+1},\bm{\Omega}^{j+1}\right),
\end{align}
By Proposition~\ref{thm:prop1}, multiplying \eqref{eq:permuMarkovGnn} by $\bm\Pi$ gives $\Phi_1(\bm\Pi\bm\Omega^j,\bm\Pi\bm A\bm\Pi^\top)=\bm\Pi\bm\Omega^{j+1/2}$. Substitution into the definition of $\hat\Phi_1$ reduces the claim to
\begin{align}
&\bm\Pi_s^\textnormal{T}\Phi_2\Bigl(\bm\Pi^r\bm r,\bm\Psi,\bm\Pi^x\bm\lambda^j,\bm Q\bm\beta^j,\nonumber\\
&\hspace{7em}\bm\Pi\bm\Omega^{j+1/2},\bm\xi\Bigr)\nonumber\\
   &=\left(\bm \mu^{j+1},\bm \lambda^{j+1},\bm \beta^{j+1},\bm{\Omega}^{j+1}\right),
\end{align}In each hyper layer, $\bm{r}[l]=\bm y_{l}, \forall l \in [L]$ are the universal inputs. Besides, in the $j$-th hyper layer, we denote the entries of the corresponding inputs as $\bm{\lambda}^{(j)}[i]={\left \langle\lambda_{n,l}\right\rangle}^{j}$, $\bm\beta^{(j)}[l]=\langle\beta_l\rangle^j$, $\bm{\zeta}^{j+1/2}[i]=\bm{\Omega}^{j+1/2}[i]=\zeta_{n,l}^{j+1/2}$,  $\bm{\tilde \zeta}^{j+1/2}[i]=\bm{\Omega}^{j+1/2}[LN+i]={\tilde\zeta_{n,l}}^{j+1/2}$ for $i=1,\ldots, LN$ while the corresponding outputs are $\bm \mu^{j+1}[i]=\mu_{n,l}^{j+1}$, $\bm{\lambda}^{(j+1)}[i]={\left \langle\lambda_{n,l}\right\rangle}^{j+1}$, $\bm\beta^{(j+1)}[l]=\langle\beta_l\rangle^{j+1}$, $\bm{\zeta}^{(j+1)}[i]=\bm{\Omega}^{j+1}[i]={\zeta_{n,l}}^{j+1}$,  $\bm{\tilde \zeta}^{(j+1)}[i]=\bm{\Omega}^{j+1}[LN+i]={\tilde\zeta_{n,l}}^{j+1}$ for $i=1,\ldots, LN$. As specified before, we have $i=(l-1)N+n$.
 The permuted graph according to permutation matrix $\bm \Pi$ and $\bm \Pi^r$  can be seen as an index-wise permutation operation on the inputs. We show the permutation equivariance among index $l$ in $\mathcal{V}_A$ and  $\mathcal{V}_B$, using the same grid permutation in both vertex blocks. Write $l^{\prime}=q(l)$ and $\bm\pi(i)=(l^{\prime}-1)N+n$. \\
 

        Let the permutated universal input variables of $l$-th be $\hat {\bm{r}}$ which satisfies
        \begin{align}
            \hat {\bm{r}}[l]=(\bm{\Pi}^r \bm{r})[l].
        \end{align}
        Besides, let the other permutated input variables of $i$-th at the $j$-th hyper-layer be $\hat {\bm{\lambda}}^{(j)}, \hat {\bm{\beta}}^{(j)}, \hat {\bm{\zeta}}^{j+1/2}, \hat {\bm{\tilde \zeta}}^{j+1/2}$ which satisfies
        \begin{align}
        & \hat {\bm{\lambda}}^{(j)}[i]=(\bm\Pi^x \bm{\lambda}^{(j)})[i],& \hat{\bm\beta}^{(j)}[l]=(\bm Q\bm\beta^{(j)})[l],\\
           & \hat{\bm\zeta}^{j+1/2}[i]=(\bm\Pi^x\bm\zeta^{j+1/2})[i],&
            \hat {\bm{\tilde \zeta}}^{j+1/2}[i]=(\bm\Pi^x \bm{\tilde \zeta}^{j+1/2})[i]
        \end{align}
       Due to  Definition \ref{def:Anpi} of the partial permutation operator and Definition \ref{def:pir} of the input permutation operator, we have
    \begin{align}
   &i=(l-1)N+n,\hat {\bm{r}}[\bm \pi^r_l (l)]=\bm{r}[l],\label{eq:rn}\\
   & \hat {\bm{\lambda}}^{(j)}[\bm\pi(i)]=\bm{\lambda}^{(j)}[i],
    \hat {\bm{\beta}}^{(j)}[l^{\prime}]=\bm{\beta}^{(j)}[l],\label{eq:betan}\\
   & \hat {\bm{\zeta}}^{j+1/2}[ \bm\pi(i)]=\bm{\zeta}^{j+1/2}[i],
    \hat {\bm{\tilde \zeta}}^{j+1/2}[\bm\pi(i)]=\bm{\tilde \zeta}^{j+1/2}[i]\label{eq:tzetan}
\end{align}
Then, for \textbf{Update $\bm x$} in the lines 1-4 in Algorithm \ref{alg:VBI Module}, write $\beta_l^{(j)}=\langle\beta_l\rangle^j$ and $\bm\lambda_l^{(j)}=\langle\bm\lambda_l\rangle^j$. We have
\begin{align}
    \bm \Lambda_l^{(j)} &\triangleq \beta_l^{(j)} {\bm \Psi}^\textnormal{T} {\bm \Psi}+ \text{diag}(\bm{\lambda}_l^{(j)})\\
    \bm b_l^{(j)} &\triangleq \beta_l^{(j)}  {\bm \Psi}^\textnormal{T}  \bm{r}[l] \label{eq:n1}\\
    \bm{\mu}_l^{(j+1)}&\! =\! \textbf{Opt-CGD}\left(\bm \Lambda_l^{(j)}, \bm b_l^{(j)}\right)\label{eq:n2}\\
    \tilde{\bm \Sigma}_l^{(j+1)}&= \operatorname{diag}(\bm \Lambda_l^{(j)})^{-1}\label{eq:n4}
    \end{align}
    \begin{align}
    \hat{\bm\Lambda}_{l^{\prime}}^{(j)} \triangleq &\hat\beta_{l^{\prime}}^{(j)} {\bm \Psi}^\textnormal{T} {\bm \Psi}+ \text{diag}(\hat{\bm\lambda}_{l^{\prime}}^{(j)})\label{eq:n5}\\
    \hat{\bm b}_{l^{\prime}}^{(j)} &\triangleq \hat\beta_{l^{\prime}}^{(j)}  {\bm \Psi}^\textnormal{T}  \hat {\bm{r}}[\bm \pi^r_l (l)] \label{eq:n6} \\
    \hat{\bm\mu}_{l^{\prime}}^{(j+1)}\! 
    \!\overset{(a)}{=}&\! \textbf{Opt-CGD}\left(\bm \Lambda_l^{(j)}, \bm b_l^{(j)}\right)\label{eq:n7}\\
    \hat{\tilde{\bm\Sigma}}_{l^{\prime}}^{(j+1)}
     \overset{(b)}{=}& \operatorname{diag}(\bm\Lambda_l^{(j)})^{-1}\label{eq:n9}
 \end{align}
where $(a)$ holds due to (\ref{eq:n5}), (\ref{eq:n6}) and (\ref{eq:rn})--(\ref{eq:betan}), since equal CG systems with equal starting vectors give equal iterates, while $(b)$ is derived from (\ref{eq:n5}) and (\ref{eq:betan}). Since (\ref{eq:n7}) is exactly equivalent to (\ref{eq:n2}) and (\ref{eq:n9}) is exactly equivalent to (\ref{eq:n4}), we have 
\begin{align}
    \hat{\bm\mu}_{l^{\prime}}^{(j+1)}&=\bm{\mu}_l^{(j+1)}, 
    \hat{\tilde{\bm\Sigma}}_{l^{\prime}}^{(j+1)}&=\tilde{\bm \Sigma}_l^{(j+1)}.\nonumber
\end{align}

The same results can be obtained for \textbf{Update $\bm \lambda$}, \textbf{Update $\bm v$}, and \textbf{Update $\bm \beta$} steps in Algorithm \ref{alg:VBI Module}. The first two updates apply identical componentwise functions at $l$ and $l^{\prime}$. For each fixed $\bm w_p$ in $\bm\xi$, the auxiliary CG systems have the same matrix and right-hand side $\bm\Psi^\top\bm w_p$. Thus both the stochastic trace term and the squared residual in the $\beta$ update agree.
The grid-indexed initial values satisfy the same correspondence by Theorem~\ref{thm:thm1}. Induction over the hyperlayers therefore gives the result for the common permutation of both vertex types. The output Markov-GNN retains the type-$A$ block, and the final IVBI mean solve again satisfies (\ref{eq:n7}). The output satisfies
\begin{align*}
   \hat {\bm{\mu}}^{(J+1)}[\bm \pi (i)]&=\bm{\mu}^{(J+1)}[i],  \forall i \in [LN].
\end{align*}
Due to the fact that $\{{\hat{\bm x}}_l\}_{l=1}^L=\{{\bm\mu}_l\}_{l=1}^L$ is the final output and $\bm{\chi}=[\hat{\bm{x}}_1^\textnormal{T},\ldots,\hat{\bm{x}}_L^\textnormal{T}]^\textnormal{T}$, we can have
\begin{align*}
   \hat {\bm{\chi}}[\bm \pi (i)]&=\bm{\chi}[i],  \forall i \in [LN].
\end{align*}
Since the mapping of AMVB-GNN is the composition of the above hyperlayers and the output modules in Algorithm~\ref{alg:MVB-GNN},  we have $\bm\Pi^x \bm{\chi}=\hat {\bm \chi}$ and 
\begin{align*}
    \Phi (\bm{\Pi}^r   \bm{r}, \bm{\Pi}  \bm{A}\bm{\Pi} ^\textnormal{T}) = \hat {\bm \chi}=\bm\Pi^x \bm{\chi}=\bm\Pi^x \Phi(\bm{r},\bm{A}).
\end{align*}}
}}}}} 

\end{document}